# Structural and thermodynamic origins of the residual multiparticle entropy minimum in fractional-dimensional hard-sphere fluids

Shiqi Zhou[*]

School of Physics, Central South University, Changsha, Hunan, P. R. China

* Author to whom correspondence should be addressed. Electronic mail: chixiayzsq@163.com

**Abstract:** At what dimension does a description based on pairs most severely underestimate the entropy loss of a hard-sphere fluid? We find that even the existence of an interior minimum depends on how pressure is calculated from pair structure. We minimize the residual multiparticle entropy, the excess entropy minus its pair contribution, over packing fraction at each dimension. With a common equation of state, the resulting curves have minima near dimensions 2.35 for an interpolation between hard rods and hard spheres, 2.24 for the Percus–Yevick closure, and 2.18 for the hypernetted-chain closure. When each closure supplies its own contact pressure, both integral-equation curves decrease at every sampled step between two and three dimensions. The interpolation retains its minimum. We prove that the leading dilute contribution in the direct interpolation becomes strictly more negative with dimension. At the finite-density minimum, the excess and pair entropies change at equal rates with dimension. Neighbors beyond two diameters contribute only 5% of the structural integral outside the core but 9% of its dimension derivative. Using the pressure derivative in place of density fluctuations to estimate compressibility shifts the minimum from 2.3538 to 2.3831, reproducing the earlier estimate. Interpreting either dimension geometrically requires independent measurements of the space accessible to neighboring particles. For three-dimensional colloids, free-energy uncertainties limit even the determination of the residual entropy sign.

Keywords: Residual multiparticle entropy, Hard spheres, Fractional dimensions, Ornstein–Zernike equation, Thermodynamic consistency, Colloids

## 1. Introduction

Two neighbors of a hard sphere must avoid both the central particle and each other. The radial distribution counts neighbors at each distance but cannot specify which arrangements of several neighbors occur together. Excluded volume thus constrains the angular arrangements of neighboring particles even when all their distances from the central sphere are fixed.

In the correlation expansion of Nettleton and Green [1], the excess entropy per particle in the ideal-gas convention is $s_{\mathrm{ex}} = \sum_{n \geq 2} s_n$. Baranyai and Evans [2] formulated the pair term for canonical simulations. The accuracy of a truncation depends on the grouping of terms [3]. The residual multiparticle entropy (RMPE), $\Delta s = s_{\mathrm{ex}} - s_2$, measures the net contribution of all orders beyond pairs. Where $\Delta s < 0$, retaining only $s_2$ overestimates the entropy by $-\Delta s$. Contributions of different orders can cancel, so this difference cannot measure the strength of any one correlation function.

The zero of the RMPE has been associated with ordering [4], although it can differ from the freezing density [5] and occurs even for hard rods [6]. Its minimum poses a different question. For each dimension $d$ we choose the packing fraction $\phi_m(d)$ at which the RMPE is lowest and write $M(d) = \Delta s[d, \phi_m(d)]$. An interior minimum of $M$ at $d^*$ would identify where the pair approximation misses the largest net entropy loss among the states compared. A minimum in packing fraction at every $d$ need not produce a minimum in $M(d)$.

For hard spheres, the virial pressure depends on the radial distribution function (RDF) at contact, whereas the pair entropy samples the entire range of separations. An approximate RDF can yield different isothermal compressibilities from the pressure derivative and from density fluctuations. One example is the Percus–Yevick (PY) approximation [7], whose integral equation for three-dimensional hard spheres was solved analytically by Wertheim [8] and Thiele [9]. The Carnahan–Starling equation of state for hard spheres [10] and the Henderson equation of state for hard disks [11] allow us to vary the thermodynamic input and examine its influence on the minimum.

Changing dimension alters the number of positions available at a given radius and the restrictions that neighboring particles impose on one another. On a percolating cluster one can count positions reached along accessible paths [12]. Here $d$ is the continuous parameter in the interpolation between hard rods and hard spheres proposed by Santos and López de Haro [13]. For this model Santos, Saija, and Giaquinta [14] found that the packing fractions of the minimum and the zero both decrease with $d$, while $M(d)$ reaches its lowest value near $d = 2.383$. Whether this last observation reflects a general feature of hard-core correlations is an open question.

We reproduce the reported dimension and ask what fixes its value. The dilute expansion for hard spheres [15] motivates a test of whether three-particle exclusion at leading order can account for the minimum. At finite density, we follow the slope of $M$ by separating compression work from the contributions of successive coordination shells.

To test whether the minimum survives a change in the description of pair structure, we solve the Ornstein–Zernike (OZ) equation with the PY [7] and hypernetted-chain (HNC) [16] closures. In both cases, replacing a common pressure law by the pressure inferred from each solution at contact removes the minimum across the sampled dimensions. Thus a dimension inferred from the interpolation alone cannot yet be attributed to hard-core geometry.

Section 2 defines the model and the two routes to the RMPE. Section 3 derives the low-density expansion, the stationarity conditions, and the response to perturbations. Section 4 presents the numerical results and examines what can be tested with bulk colloids and confined fluids. Section 5 gives our conclusions.

## 2. Methods

### 2.1. Thermodynamic and structural quantities

All entropies are expressed per particle in units of $k_{\mathrm{B}}$ and distances are measured in units of the hard-core diameter $\sigma$. The dimensionally continued packing fraction is

$$\phi = \frac{(\pi/4)^{d/2}}{\Gamma(1+d/2)} \rho\sigma^d. \tag{1}$$

Equation (1) gives the occupied length, area, or volume fraction at integer dimension. We write $B(d) = 2^{d-1}$ and $C(d) = dB(d)$. Santos and López de Haro [13] approximate the contact value by

$$g_c(d,\phi) = \frac{1-k_d\phi}{(1-\phi)^2}, \tag{2}$$

$$k_d = \frac{(5-d)(2-d)}{4} + (3-d)(d-1)k_2, \qquad k_2 = \frac{2\sqrt{3}}{\pi} - \frac{2}{3}. \tag{3}$$

The virial compressibility factor and the dimensionless isothermal susceptibility are

$$Z(d,\phi) = 1 + B(d)\phi g_c(d,\phi), \tag{4}$$

$$\chi_v^{-1}(d,\phi) = \frac{\partial[\phi Z(d,\phi)]}{\partial\phi} = 1 + B(d)\phi\frac{2-k_d\phi(3-\phi)}{(1-\phi)^3}. \tag{5}$$

Because the hard-core interaction is athermal, the excess entropy is minus the dimensionless excess Helmholtz free energy. Integrating Eq. (4) at fixed $d$ gives

$$s_{\mathrm{ex}}(d,\phi) = -B(d)\int_0^{\phi} g_c(d,t)\,dt. \tag{6}$$

Substituting Eq. (2) into Eq. (6) results in

$$s_{\mathrm{ex}} = -B(d)\left[\frac{(1-k_d)\phi}{1-\phi} - k_d\ln(1-\phi)\right]. \tag{7}$$

At each chosen $d$ and $\phi$, we select a hard-rod fluid and a PY hard-sphere fluid with the same contact value $g_c$ as the target fluid. Solving the respective contact equations $g_c = 1/(1-\eta_1)$ and $g_c = (1+\eta_3/2)/(1-\eta_3)^2$ gives

$$\eta_1 = 1 - \frac{1}{g_c}, \qquad \eta_3 = \frac{1+4g_c-\sqrt{1+24g_c}}{4g_c}. \tag{8}$$

The subscripts 1 and 3 in Eq. (8) denote the rod and sphere reference fluids. At $d = 2$ the disk area fraction fixes the contact value, and hence both reference fractions. The interpolation uses no independent disk RDF. Its weights are fixed by the moment $H = -\int_0^\infty r\,[G(r) - 1]\,\mathrm{d}r$ [13],

$$H(d,\phi) = \frac{1/2 - A_d\phi + C_d\phi^2}{1+(d-1)\phi[1+(3-d)(1-2k_2)(3-\phi)\phi]}, \tag{9}$$

where $A_d = (2-d)(63-23d)/60 + 3(d-1)(3-d)k_2/4$ and $C_d = (2-d)(8-3d)/20 + (d-1)(3-d)k_2/4$. Substitution of $d = 1$ and $d = 3$ in Eq. (9) gives $H_1$ and $H_3$, respectively. Requiring the weighted sum of the two reference RDFs to reproduce the target moment fixes the mixing coefficient $\alpha$ and the continued RDF $G$,

$$\alpha = \frac{H(d,\phi)-H_3(\eta_3)}{H_1(\eta_1)-H_3(\eta_3)}, \tag{10}$$

$$G(r;d,\phi) = \alpha g_1(r;\eta_1) + (1-\alpha)g_3(r;\eta_3). \tag{11}$$

For the one-dimensional reference fluid the exact RDF is

$$g_1(r;\eta) = \frac{1}{\eta}\sum_{\ell=1}^{\infty}\left(\frac{\eta}{1-\eta}\right)^{\ell}\frac{(r-\ell)^{\ell-1}}{(\ell-1)!}e^{-\eta(r-\ell)/(1-\eta)}\Theta(r-\ell). \tag{12}$$

For every fixed $r$, only finitely many terms of Eq. (12) contribute. Its Laplace transform is

$$\widehat{g}_1(s;\eta) = \frac{e^{-s}}{\eta[1+s(1-\eta)/\eta-e^{-s}]}. \tag{13}$$

For hard spheres, the Wertheim–Thiele solution [8, 9] can be written in terms of the Laplace transform of $rg_3(r;\eta)$ [13],

$$\widehat{G}_3(s;\eta) = \frac{sF(s;\eta)e^{-s}}{1+12\eta F(s;\eta)e^{-s}}, \tag{14}$$

$$F(s;\eta) = -\frac{1+L_1s}{12\eta(1+S_1s+S_2s^2+S_3s^3)}, \tag{15}$$

where $L_1 = (1+\eta/2)/(1+2\eta)$, $S_1 = -3\eta/[2(1+2\eta)]$, $S_2 = -(1-\eta)/[2(1+2\eta)]$, and $S_3 = -(1-\eta)^2/[12\eta(1+2\eta)]$. We consider states at which the denominator in Eq. (10) is nonzero. On compact radial intervals outside the core we assume a positive lower bound for the RDF and piecewise bounded parameter derivatives through second order. At large distances we assume exponential decay of $G - 1$ and these derivatives, locally uniformly in the state variables. Section 3.2 treats the removable singularity at zero density.

## 2.2. Entropy convention and thermodynamic routes

The following function measures the departure of the RDF from its uncorrelated value of one,

$$\Psi(x) = x\ln x - x + 1, \qquad x \geq 0, \qquad \Psi(0) = 1. \tag{16}$$

The pair entropy per particle follows by integrating Eq. (16) over all separations,

$$s_2(d,\phi) = -C(d)\phi \int_0^\infty r^{d-1}\, \Psi[G(r;d,\phi)]\, dr. \tag{17}$$

Unlike the contact value, the pair entropy in Eq. (17) depends on the entire RDF. The integral of the total correlation function gives the reduced isothermal compressibility,

$$\chi_c = 1 + 2C(d)\phi \int_0^\infty r^{d-1}\, [G(r) - 1]\, \mathrm{d}r. \tag{18}$$

Thermodynamic consistency requires agreement between Eqs. (5) and (18). For the interpolation, direct integration gives $\Delta_c = s_{\mathrm{ex}} - s_2$. The virial prescription $\Delta_v$ replaces the fluctuation term in this expression by the susceptibility derived from pressure [14]. Both use Eq. (7) for $s_{\mathrm{ex}}$. Changing this prescription at fixed RDF and changing the pressure law used to compute the compression work are distinct tests.

## 3. Analytical results

### 3.1. Pair entropy and the effect of a finite observation radius

Since $G = 0$ inside the core and $\Psi(0) = 1$, the part of the radial integral in Eq. (17) from zero to one equals $1/d$. Define the contribution outside the core by

$$J(d,\phi) = \int_1^\infty r^{d-1}\, \Psi[G(r;d,\phi)]\, dr. \tag{19}$$

Separating the hard core from the integral in Eq. (17) gives

$$D(d,\phi) \equiv \Delta_c(d,\phi) = s_{\mathrm{ex}}(d,\phi) + B(d)\phi + C(d)\phi J(d,\phi). \tag{20}$$

In Eq. (20), $s_{\mathrm{ex}} + B\phi$ is the excess entropy after removal of the hard-core part of $s_2$. Since $\Psi(x) \geq 0$ and $\Psi''(x) = 1/x$ for $x > 0$, $J$ is nonnegative and convex in $G$. The minus sign in Eq. (17) makes the pair entropy concave. Consequently, spatial averaging of an RDF before evaluating the entropy can affect the inferred RMPE.

A microscope records pairs only up to a finite separation. To estimate how much entropy is missed, we need to know how rapidly the integrand tends to zero as the RDF approaches one. Combining $G \ln G$ and $G - 1$ before integration cancels the term linear in the deviation from one.

Let $h = G - 1$. Taylor’s theorem with an integral remainder gives, for $h > -1$,

$$\Psi(1 + h) = h^2 \int_0^1 \frac{1-t}{1+th}\, dt. \tag{21}$$

Indeed, the function on the left vanishes at $h = 0$ together with its first derivative and has second derivative $1/(1 + h)$. Consequently, if $|h| \leq \epsilon < 1$,

$$\frac{h^2}{2(1+\epsilon)} \leq \Psi(1 + h) \leq \frac{h^2}{2(1-\epsilon)}. \tag{22}$$

Equation (22) shows that halving a small deviation from unity reduces its leading contribution to the entropy by a factor of four. Integrating $G \ln G$ alone would retain a term linear in $h$. For comparison, the logarithm also admits the integral representation

$$x \ln x = \int_0^\infty \left[ \frac{x}{1+u} - \frac{x}{x+u} \right] du. \tag{23}$$

For an exponentially decaying correlation tail, the integral of the absolute value over $u$ equals $|x \ln x|$, which is integrable over $r$ with the radial weight. Fubini’s theorem therefore applies to Eq. (23). For estimating the error in $s_2$, the quadratic dependence in Eq. (21) gives a faster decay.

**Proposition 1 (radial truncation bound).** Suppose there are constants $K > 0$, $\kappa > 0$, and $p \geq 0$ such that $|h(r)| \leq K r^{-p} e^{-\kappa r}$ for $r \geq R$, and suppose $K R^{-p} e^{-\kappa R} \leq \epsilon < 1$. Then the absolute error incurred by replacing the integral in Eq. (19) by its interval from 1 to $R$ obeys

$$|\delta s_2| \leq \frac{C(d)\phi K^2}{2(1-\epsilon)} \int_R^\infty r^{d-1-2p} \, e^{-2\kappa r} \, dr. \tag{24}$$

Writing the integral in terms of the upper incomplete gamma function yields

$$|\delta s_2| \leq \frac{C(d)\phi K^2}{2(1-\epsilon)} \frac{\Gamma(d-2p, 2\kappa R)}{(2\kappa)^{d-2p}}. \tag{25}$$

*Proof.* Insert the assumed bound on $h$ into Eq. (22) and integrate to obtain Eq. (24). The substitution $u = 2\kappa r$ gives Eq. (25). The integral remains finite for negative $d - 2p$ because its lower limit is positive.

For a measured RDF, Eq. (25) bounds the omitted entropy only if the stated envelope holds beyond the last reliable separation $R$. The size of a microscope image or simulation box alone cannot establish this. One can estimate the decay from resolved oscillations and repeat the integral with several smaller cutoffs.

Under the assumptions of Sec. 2.1, $\Psi(G)$, $\ln(G)\partial_\phi G$, and the corresponding derivatives with respect to dimension are integrable with the radial weight. Differentiating Eq. (19) gives

$$J_\phi = \int_1^\infty r^{d-1} \ln G \, G_\phi \, dr, \tag{26}$$

$$J_d = \int_1^\infty r^{d-1} \left[ \ln r \, \Psi(G) + \ln G \, G_d \right] dr. \tag{27}$$

The chain rule applied to Eq. (11), for $x = d$ or $\phi$, yields

$$G_x = \alpha_x (g_1 - g_3) + \alpha \eta_{1,x} \left( \partial_\eta g_1 \right) + (1 - \alpha) \eta_{3,x} \left( \partial_\eta g_3 \right). \tag{28}$$

The derivatives of $\alpha$ and $\eta_i$ follow from Eqs. (8)–(10) for $i = 1,3$. Equation (26) varies the density at fixed dimension. The two terms in Eq. (27) distinguish a change in the shell volume, which gives the factor $\ln r$, from a redistribution of neighbors at the same radius, given by Eq. (28). The former increases the weight of distant shells. The latter can have either sign. The bounds in Sec. 2.1 also permit a second differentiation of $D$.

### 3.2. Low-density expansion and monotonicity of the quadratic coefficient

Expanding the contact value in Eq. (2) gives

$$g_c = 1 + (2 - k_d)\phi + (3 - 2k_d)\phi^2 + O(\phi^3). \tag{29}$$

Integration of Eq. (29) using Eq. (6) gives

$$s_{\mathrm{ex}} = -B\phi - \frac{B}{2}(2 - k_d)\phi^2 - \frac{B}{3}(3 - 2k_d)\phi^3 + O(\phi^4). \tag{30}$$

For $r > 1$, write $G = 1 + \phi u_d(r) + O(\phi^2)$. We assume that the remainder divided by $\phi^2$ has a bounded, exponentially decaying envelope for sufficiently small densities. This permits integration of the expansion term by term. Since $\Psi(1 + h) = h^2/2 + O(h^3)$, the structural term in Eq. (20) starts at third order. Combining it with Eq. (30) gives

$$D(d, \phi) = -\mathcal{A}_2(d)\phi^2 + \mathcal{A}_3(d)\phi^3 + O(\phi^4), \tag{31}$$

$$\mathcal{A}_2(d) = 2^{d-2}(2 - k_d), \qquad \mathcal{A}_3(d) = \frac{C(d)}{2}Q_d - \frac{B(d)}{3}(3 - 2k_d), \tag{32}$$

where $Q_d = \int_1^\infty r^{d-1} u_d^2(r)\, dr$. In Eq. (31) the terms linear in packing fraction cancel in $s_{\mathrm{ex}} - s_2$. The leading residual term is of order $\phi^2$, as expected for three-particle exclusion [15]. Correlations outside the core enter the direct integral at order $\phi^3$.

The question is whether the magnitude of the quadratic term can turn over between one and three dimensions. The explicit coefficient in Eq. (32) allows us to answer this for the direct route.

**Proposition 2 (monotonicity of the quadratic coefficient).** The function $\mathcal{A}_2(d)$ in Eq. (32) is positive and strictly increasing on $[1,3]$.

*Proof.* Differentiating Eq. (3) yields

$$k'_d = \frac{2d-7}{4} + (4 - 2d)k_2. \tag{33}$$

The derivative in Eq. (33) is linear in $d$. It equals $-0.3780$ at $d = 1$ and $-1.1220$ at $d = 3$ to four decimal places. Thus $k_d$ decreases from $1$ to $-1/2$. Differentiating the coefficient gives

$$\mathcal{A}'_2(d) = 2^{d-2}\left[(2 - k_d)\ln 2 - k'_d\right] > 0. \tag{34}$$

Since $2 - k_d > 0$ and $k_d' < 0$, Eq. (34) proves strict monotonicity.

At fixed packing fraction the leading term in Eq. (31) is strictly decreasing in $d$. An interior minimum of the direct RMPE therefore requires terms beyond quadratic order. This statement applies to the interpolation of Eq. (11). Section 3.4 examines the effect of replacing its susceptibility.

A low-density test would plot $-\Delta_c/\phi^2$ against $\phi$ and extrapolate to zero. The predicted intercepts for rods, disks, and spheres are 0.5, 1.564, and 5.0, respectively. These three measurements can test the predicted values at integer dimensions. The proof of monotonicity between them uses the specified interpolation.

The first-order density corrections to the two reference RDFs vanish beyond two particle diameters. This finite range reduces the cubic coefficient to a sum. For hard rods and PY hard spheres, respectively [13],

$$\gamma_1(r) = (2-r)\Theta(2-r), \qquad \gamma_3(r) = \frac{1}{2}(2-r)^2(4+r)\Theta(2-r), \tag{35}$$

for $r \geq 1$. Set $a_d = 2 - k_d$. Contact matching in Eq. (8) gives $\eta_1 = a_d\phi + O(\phi^2)$ and $\eta_3 = 2a_d\phi/5 + O(\phi^2)$. From Eqs. (9) and (10), the limiting mixing weight is

$$\alpha_0(d) = \frac{A_d + (d-1)/2 - 11a_d/25}{17a_d/75}. \tag{36}$$

To obtain Eq. (36), expand $H_1 = 1/2 - (2/3)\eta + O(\eta^2)$, $H_3 = 1/2 - (11/10)\eta + O(\eta^2)$, and $H = 1/2 - [A_d + (d-1)/2]\phi + O(\phi^2)$ in Eq. (10). The removable $0/0$ form at zero density is thereby resolved. The weight correctly becomes one and zero at $d = 1$ and $d = 3$.

Substituting Eq. (35) and the limiting mixing weight into Eq. (11) gives

$$u_d(r) = \begin{cases} p_d(2-r) + q_d(2-r)^2(4+r), & 1 \leq r \leq 2, \\ 0, & r > 2, \end{cases} \tag{37}$$

where $p_d = \alpha_0 a_d$ and $q_d = (1-\alpha_0)a_d/5$. Expanding the polynomial in Eq. (37) as $u_d(r) = \sum_{j=0}^{3} b_j r^j$ gives $b_0 = 2p_d + 16q_d$, $b_1 = -p_d - 12q_d$, $b_2 = 0$, and $b_3 = q_d$. Integrating its square with the radial weight yields

$$Q_d = \sum_{i=0}^{3} \sum_{j=0}^{3} b_i b_j \frac{2^{d+i+j} - 1}{d+i+j}. \tag{38}$$

Equations (32), (36), and (38) give the first two nonzero coefficients without integration over distant shells. For rods we obtain $\mathcal{A}_2(1) = 1/2$ and $\mathcal{A}_3(1) = -1/6$. For spheres we obtain $\mathcal{A}_2(3) = 5$ and $\mathcal{A}_3(3) \simeq 5.8905$. The cubic coefficient $\mathcal{A}_3$ changes sign at $d_c \simeq 1.9216$. This zero concerns the dilute expansion. Locating the minimum of the full RMPE requires a separate calculation.

Figure 1 shows where the cubic term begins to offset the leading entropy loss. For $A_3 > 0$ the truncated series has a stationary point at $\phi = 2A_2/(3A_3)$. This expression is useful only if the omitted terms are small at that density. Pair entropy can itself change rapidly near freezing, as found in simulations of two-dimensional fluids [17].

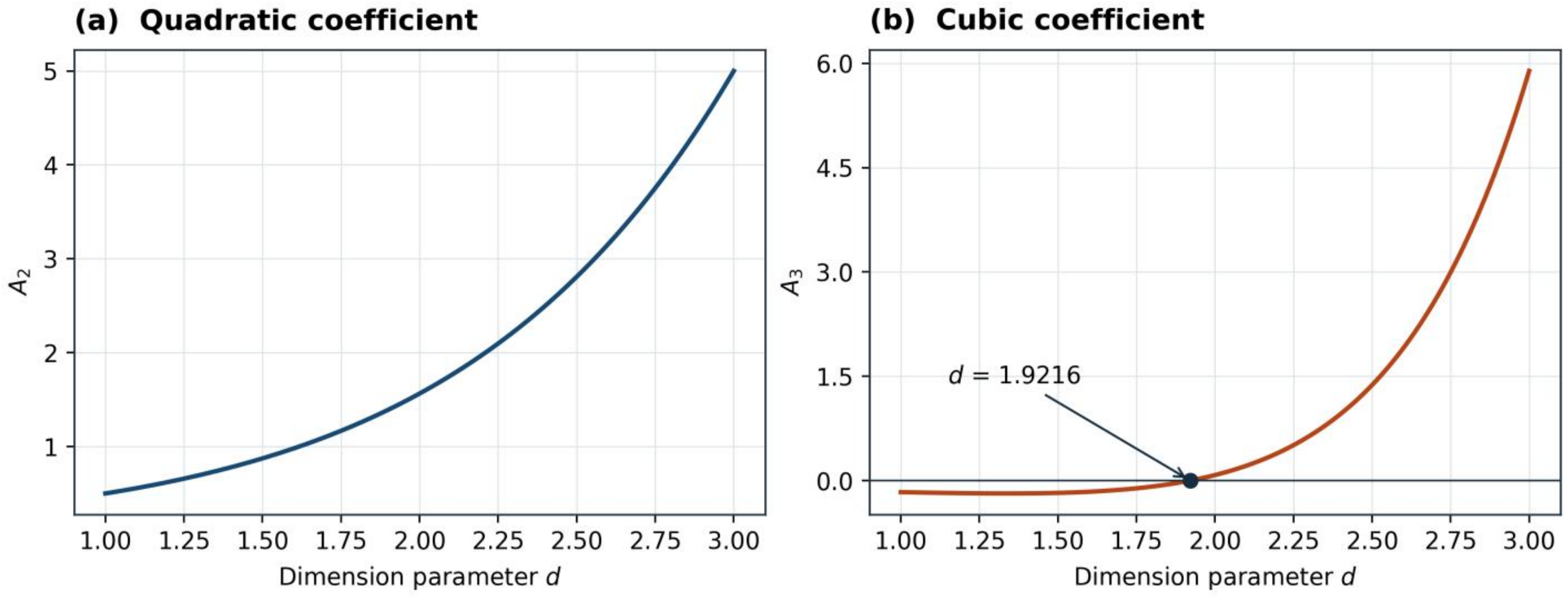

*Figure 1. Low-density coefficients determined by Eqs. (32) and (36)–(38). Panel (a) shows the strictly increasing quadratic coefficient. Panel (b) shows the cubic coefficient and its zero near $d_c = 1.9216$.*

### 3.3. Stationarity equations and stability under structural perturbations

At fixed dimension the contact value determines the thermodynamic slope through $\partial_\phi s_{\mathrm{ex}} = -Bg_c$. Differentiating Eq. (20) with respect to packing fraction gives

$$D_\phi = B(1 - g_c) + C\left[J + \phi J_\phi\right]. \tag{39}$$

Using $B' = B\ln 2$ and $C' = B(1 + d\ln 2)$, its dimensional derivative is

$$D_d = s_{\mathrm{ex},d} + B\phi\ln 2 + B\phi(1 + d\ln 2)J + C\phi J_d. \tag{40}$$

The remaining thermodynamic derivative in Eq. (40) follows from Eq. (7). With $F = (1 - k_d)\phi/(1 - \phi) - k_d\ln(1 - \phi)$, it is

$$s_{\mathrm{ex},d} = -B\ln 2\, F + Bk'_d\left[\frac{\phi}{1-\phi} + \ln(1 - \phi)\right]. \tag{41}$$

**Theorem 1 (extremal continuation dimension).** Let $D$ be twice continuously differentiable near a nondegenerate interior minimum $\phi_m(d)$, so that $D_\phi = 0$ and $D_{\phi\phi} > 0$. The function $M(d) = D[d, \phi_m(d)]$ is locally differentiable and any interior stationary point $d^*$ of $M$ satisfies the simultaneous equations

$$D_\phi(d^*, \phi_m) = 0, \qquad D_d(d^*, \phi_m) = 0. \tag{42}$$

Equations (39)–(41) express both conditions in terms of the RDF and its derivatives. The Laplace transforms in Eqs. (13)–(15) contain exponential shifts. The resulting stationarity equations are transcendental. A sufficient condition for a strict local minimum of the optimized curve is

$$M''(d^*) = D_{dd} - \frac{D_{d\phi}^2}{D_{\phi\phi}} > 0. \tag{43}$$

*Proof.* The implicit-function theorem applied to $D_\phi[d, \phi_m(d)] = 0$ gives

$$\phi_m{}'(d) = -\frac{D_{d\phi}}{D_{\phi\phi}}. \tag{44}$$

The chain rule gives $M'(d) = D_d + D_\phi \phi_m{}' = D_d$. Differentiating once more and using Eq. (44) gives the curvature in Eq. (43).

When the density is free to readjust, the curvature in Eq. (43) is reduced from $D_{dd}$ by $D_{d\phi}^2/D_{\phi\phi}$. The minimum can therefore be shallow along the curve of optimal densities even if both coordinate curvatures are large. This local criterion does not establish uniqueness.

For the perturbation calculation, assume three continuous derivatives of $D$ and a smooth expansion $D_\epsilon = D + \epsilon R + O(\epsilon^2)$ whose remainder and first derivatives are uniformly of second order. At a nondegenerate stationary point the matrix of second derivatives is

$$\mathcal{H} = \begin{pmatrix} D_{dd} & D_{d\phi} \\ D_{d\phi} & D_{\phi\phi} \end{pmatrix}. \tag{45}$$

The diagonal entries of Eq. (45) describe the separate effects of changing dimension and packing fraction. The off-diagonal entry measures how a change in one variable alters the slope in the other. All three entries can be estimated from nearby model calculations. A concentration series for a single bulk sample gives access only to the packing-fraction direction.

Linearization of both equations in Eq. (42) gives

$$\begin{pmatrix} \delta d^* \\ \delta \phi_m^* \end{pmatrix} = -\varepsilon \mathcal{H}^{-1} \begin{pmatrix} R_d \\ R_\phi \end{pmatrix} + O(\varepsilon^2). \tag{46}$$

In particular, substitution of the Schur complement into Eq. (46) produces the explicit sensitivity

$$\frac{dd^*}{d\varepsilon} = -\frac{R_d - R_\phi D_{d\phi}/D_{\phi\phi}}{D_{dd} - D_{d\phi}^2/D_{\phi\phi}}. \tag{47}$$

For a fixed dimension, a simple zero $\phi_0(d)$ with $D_\phi(d, \phi_0) \neq 0$ responds according to

$$\frac{d\phi_0}{d\varepsilon} = -\frac{R(d,\phi_0)}{D_\phi(d,\phi_0)}. \tag{48}$$

The distinction between Eqs. (47) and (48) is experimentally relevant. A constant entropy offset moves a simple zero but leaves the stationary point unchanged. A perturbation that vanishes at the minimum can still move it if its slope along the minimizing branch is nonzero.

### 3.4. Thermodynamic-route discrepancy and quantitative error control

To compare the two compressibilities, define the logarithmic integral

$$I(d, \phi) = \int_1^\infty r^{d-1} \, G \ln G \, dr. \tag{49}$$

With Eq. (49), $\Delta_v = s_{\mathrm{ex}} - (\chi_v - 1)/2 + C\phi I$. Subtracting Eq. (20) recovers the identity derived by Santos, Saija, and Giaquinta [14],

$$\Delta_v - \Delta_c = -\frac{1}{2}(\chi_v - \chi_c). \tag{50}$$

The two prescriptions differ already at low density for generic noninteger $d$. Let $U_d = \int_1^2 r^{d-1} u_d(r)\, dr$. Equation (18) gives $\chi_c = 1 - 2B\phi + 2CU_d\phi^2 + O(\phi^3)$. Expanding Eq. (5) and applying Eq. (50) yields

$$\Delta_v - \Delta_c = \left(CU_d - 2B^2 + \frac{3}{2}Ba_d\right)\phi^2 + O(\phi^3). \tag{51}$$

Here $U_d = \sum_{j=0}^{3} b_j \left(2^{d+j} - 1\right)/(d + j)$ by Eq. (37). The coefficient in Eq. (51) is zero at each integer dimension. Indeed, $U_1 = 1/2$, $U_2 = 2 - 3a_2/4$, and $U_3 = 17/12$. At $d = 2.5$ it is 0.07668. Agreement in the leading term at the integer dimensions therefore does not extend to the intervening dimensions.

Taking $R = (\chi_c - \chi_v)/2$ in Eq. (48) gives the displacement of the zero to first order in the susceptibility mismatch,

$$\phi_0^{(v)} - \phi_0^{(c)} \simeq \frac{\chi_v - \chi_c}{2D_\phi\left(d, \phi_0^{(c)}\right)}. \tag{52}$$

Equation (52) associates the response of the zero with the local slope of the RMPE. Resolution of that slope is limited by both the density spacing and the maximum separation used in the pair integral.

Figure 2 illustrates a separate source of uncertainty arising from truncation of the direct pair integral. We set $d = 2.383$, $\phi = 0.50$, $K = 1$, $p = 0$, and $\epsilon = 0.1$ in Eq. (25).

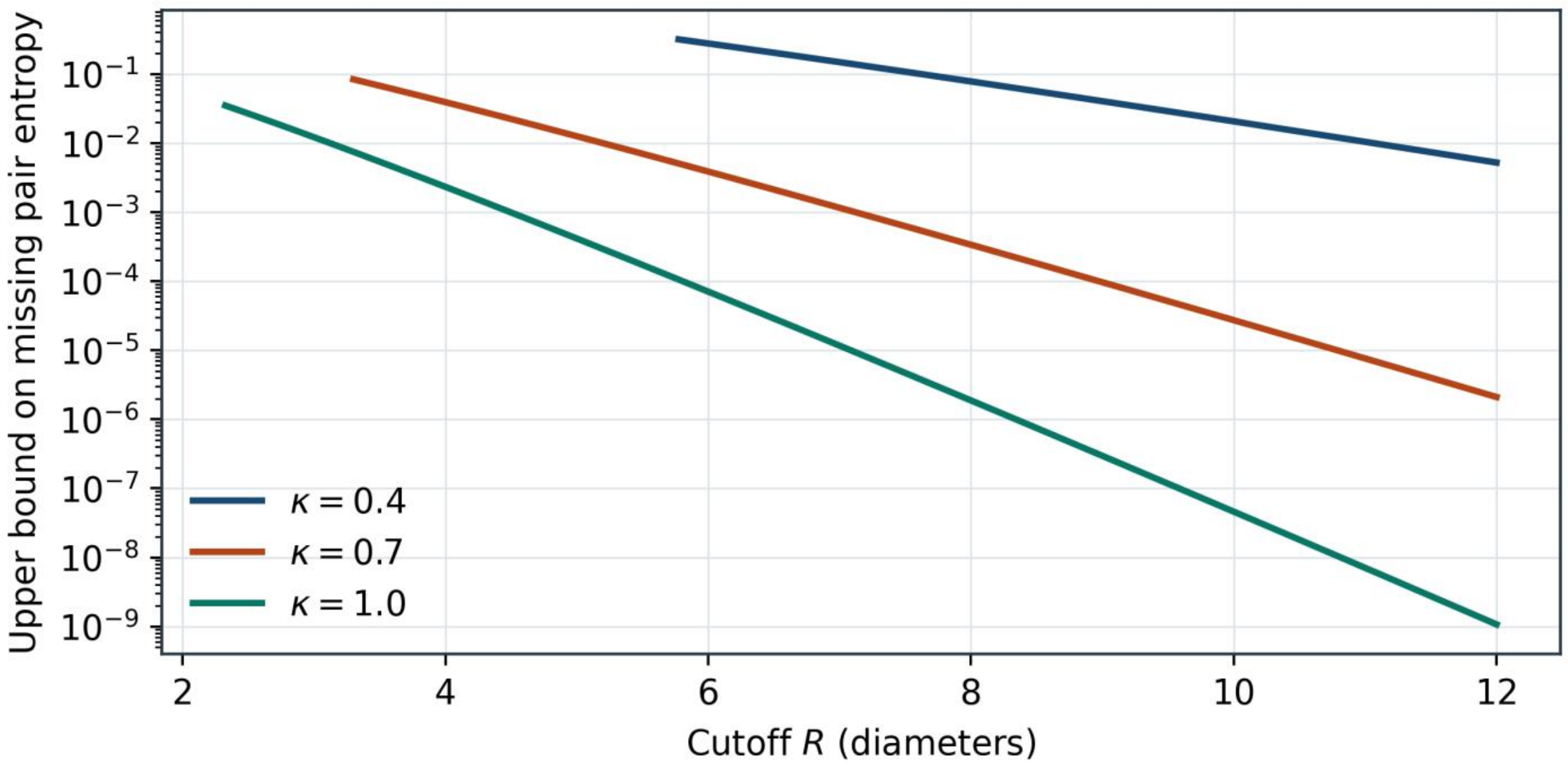

*Figure 2. Bound on the omitted pair entropy for three exponential decay rates. Each curve starts where the envelope first satisfies the small-deviation condition on the plotted grid.*

If the RMPE error is bounded by $|\delta D| \leq E$ near a simple zero, the mean-value theorem gives $|\delta\phi_0| \leq E/m$ provided $|D_\phi| \geq m > 0$ throughout the interval. For example, a bound of 0.002 on the entropy error and a minimum slope of 2 imply a displacement of at most 0.001 in the zero-crossing packing fraction, provided the perturbed zero remains in that interval. Locating $d^*$ instead requires information about derivatives, as in Eq. (46).

# 4. Results and discussion

## 4.1. Numerical reconstruction of the minimum and its curvature

We evaluated the hard-rod series in Eq. (12) and inverted Eq. (14) by expanding in powers of the delay factor $e^{-s}$. The term with delay $n$ has rational part $s(-12\eta_3)^{n-1}F^n$. For $r > n$ its inverse is the sum of residues at the three roots of the cubic denominator in Eq. (15), evaluated at $r - n$. For $r < n$ it vanishes. We divided the result by $r$ and used the weights in Eq. (11). Gauss–Legendre integration on each interval between successive integer distances then gives the direct estimate with cutoff $R$ in particle diameters,

$$D_R = s_{\mathrm{ex}} + B\phi + C\phi \int_1^R r^{d-1}\, \Psi[G(r; d, \phi)]\, dr. \tag{53}$$

The term $B\phi$ in Eq. (53) accounts for all separations inside the hard core. To obtain the virial result we added the correction in Eq. (50). Its integral contains a term linear in $G - 1$, so it converges more slowly than the integral in Eq. (53). We evaluated the susceptibility separately in Laplace space.

For $2 < d < 3$, set $L(t) = \int_0^\infty r\,[G(r) - 1]e^{-tr}\, dr$. Then $L(0) = -H$ and $L(t) = -\alpha\hat{g}_1{}'(t) + (1 - \alpha)\hat{G}_3(t) - 1/t^2$. Inserting the integral representation of $r^{d-2}$ in Eq. (18) gives

$$\chi_c = 1 + \frac{2C\phi(d-2)}{\Gamma(3-d)} \int_0^\infty t^{1-d}\, [L(0) - L(t)]\, dt. \tag{54}$$

To obtain Eq. (54), use the integral of $t^{1-d}(1 - e^{-tr})$ over the positive axis, which equals $r^{d-2}\Gamma(3 - d)/(d - 2)$ by integration by parts. For $t < 1$ we substituted $t = u^4$ and expanded the transform denominators through degree 23 to avoid cancellation. Above 50 we used $L(t) \simeq -1/t^2$ and integrated the remaining powers analytically. The omitted terms decay exponentially. The two transform intervals each used twice the number of nodes of a radial interval.

Solving Eq. (42) for the curves in Figure 3(a) at cutoffs of 8, 10, 12, and 14 diameters with a dimension step of 0.0002 gives successive virial estimates of 2.38277, 2.38306, 2.38308, and 2.38308 for $d^*$. The corresponding direct values are 2.35346, 2.35376, 2.35378, and 2.35379. At 12 diameters changing the quadrature order from 32 to 48 shifts either dimension by less than $10^{-6}$. Increasing the cutoff from 12 to 14 diameters changes the results by about $2 \times 10^{-6}$. These differences quantify numerical convergence within the model.

At a cutoff of 12 diameters and order 48 we obtain $(d^*, \phi_m^*, \Delta_v^*) = (2.38308, 0.49149, -0.38494)$, independently recovering the dimension reported in Ref. [14]. Direct integration gives $(d^*, \phi_m^*, \Delta_c^*) = (2.35378, 0.49691, -0.38023)$. At the virial minimum $\chi_c = 0.04277$ and $\chi_v = 0.05252$. Their difference contributes $-0.00488$ to the RMPE by Eq. (50) at this single state. Subtracting the two optimized depths would also include the change of state.

We solved the stationary equations by a hybrid root finder initialized near $(2.36, 0.497)$. Centered differences in $(d, \phi)$ gave both slopes, which we differentiated with the same steps to form the Hessian. Decreasing the steps from $(0.0004, 0.0002)$ to $(0.0001, 0.00005)$ preserved three significant figures in its entries. At steps $(0.0002, 0.0001)$ the virial Hessian and its eigenvalues are

$$\mathcal{H}_v \simeq \begin{pmatrix} 1.341 & 4.931 \\ 4.931 & 26.142 \end{pmatrix}, \qquad \lambda_- \simeq 0.396, \quad \lambda_+ \simeq 27.087. \tag{55}$$

The two positive eigenvalues in Eq. (55) imply that a sufficiently small displacement in any direction increases the RMPE. The lower right entry, $\partial^2 \Delta_v / \partial \phi^2$, measures the curvature when only packing fraction changes. In the quadratic approximation, increasing $\phi$ by 0.01 raises the RMPE by about 0.00131. Increasing $d$ by 0.01 at fixed $\phi$ raises it by about 0.000067. The ratio of about 19.5 refers to equal absolute steps in these coordinates.

Equation (44) gives $\mathrm{d}\phi_m/\mathrm{d}d \simeq -0.189$ at the virial minimum. A dimension increase of 0.01 lowers the optimal packing fraction by about 0.0019. Readjusting the density reduces the virial curvature to $1.341 - 4.931^2/26.142 \simeq 0.411$ by Eq. (43). The direct curvature is 0.390.

Figure 3(a) also shows the effect of using Henderson’s hard-disk contact value [11]. We replaced $k_2 = 2\sqrt{3}/\pi - 2/3$ by $7/16$ in the contact and moment formulas throughout the interpolation [13]. With the virial prescription this gives $d^* = 2.38535$ and $\Delta_v^* = -0.38457$. The shift of 0.00227 is smaller than the shift of 0.02930 between the two susceptibility estimates. A hard-disk pressure formula alone specifies no three-dimensional RDF.

To test sensitivity to the thermodynamic input alone, we held the RDF fixed and added $[(d-1)(d-2)/2](s_{\mathrm{ex}}^{\mathrm{CS}} - s_{\mathrm{ex}}^{\mathrm{PY}})$ to the direct result. Both entropies in parentheses are evaluated in three dimensions, with $s_{\mathrm{ex}}^{\mathrm{CS}} = -(4\phi - 3\phi^2)/(1-\phi)^2$ [10] and the other given by Eq. (7). This chosen polynomial leaves rods and disks unchanged and gives $d^* \simeq 2.518$ with minimum $-0.507$. The large shift depends on how the three-dimensional correction is extended to other dimensions. It illustrates the effect of changing pressure without adjusting the structure to match.

We next rescaled $G - 1$ by 1.01 or 0.99 within one radial interval while keeping the pressure fixed. Applied between one and two diameters, the two changes moved the direct minimum to 2.3424 and 2.3647, respectively. Between two and three diameters they gave 2.3527 and 2.3549. The first interval therefore has about ten times the influence on the position of the minimum in this test. Such perturbations measure sensitivity to structural errors and need not represent equilibrium RDFs.

The tilt in Figure 3(b) explains why two different values of $d^*$ can correspond to almost indistinguishable entropy losses. We fixed $d$ at each of the two stationary dimensions and minimized over packing fraction again, keeping the prescription fixed within each comparison. Moving from 2.35378 to 2.38308 raises the direct minimum by only $1.683 \times 10^{-4}$ per particle. The reverse move raises the virial minimum by $1.753 \times 10^{-4}$. Increasing the radial cutoff from 12 to 14 changes each difference by less than $3 \times 10^{-8}$. If each direct value has an absolute error bounded by $e$, the ordering of these two values is guaranteed for $e < 8.41 \times 10^{-5}$ at the 12-diameter cutoff. This is a sufficient precision for comparing two model predictions. Resolving the minimum over a continuum of dimensions would require further information about the slope.

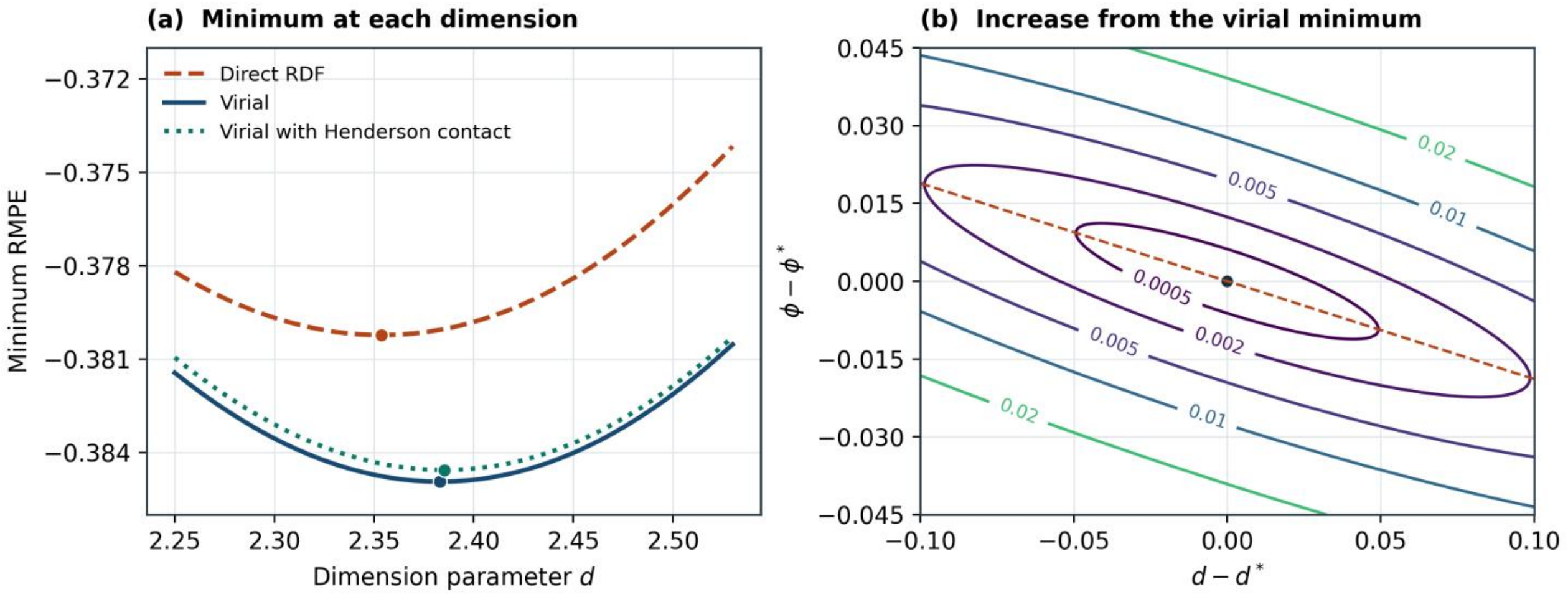

*Figure 3. (a) Minimum RMPE at each dimension for the direct and virial calculations and for the virial calculation with Henderson’s disk contact value. Dots mark the computed minima. (b) Contours of the local increase in the virial RMPE from Eq. (55). The dashed line is tangent to the curve of minimizing packing fractions.*

## 4.2. Compression work and the contributions of coordination shells

To identify which neighbors select the minimum, write Eq. (20) as $D = T + P$, with $T = s_{\mathrm{ex}} + B\phi$ and $P = C\phi J$. Compression lowers $T$ because $\partial_\phi T = B(1 - g_c) < 0$. The peaks and depleted regions of the RDF both increase the positive contribution $P$ relative to an uncorrelated exterior.

At the direct minimum calculated in Sec. 4.1, $T = -1.14117$ and $P = 0.76093$. Their packing-fraction slopes are approximately $-6.803$ and $+6.803$. Below the minimum the loss from exclusion dominates. Just above it the structural contribution grows faster, and the RMPE rises. For the virial route the susceptibility correction in Eq. (50) also contributes to the balance.

The balance with respect to dimension is more sensitive to distant neighbors. Splitting $P$ into the intervals from one to two diameters, two to three, and three to the cutoff gives 0.72414, 0.02696, and 0.00984. At fixed packing fraction their dimension derivatives are 1.335, 0.100, and 0.034. The first interval supplies about 95% of $P$, yet its slope alone falls short of cancelling $\partial_d T \simeq -1.469$ by 0.134. The remaining intervals supply that difference. Their contribution to the slope is about 9%, almost twice their share of the integral. The interval boundaries are fixed in particle diameters, so this effect cannot arise from motion of a shell boundary.

### 4.3. Response of the minimum to the compressibility correction

To separate the effect of compressibility from a change in the RDF, define $D_\lambda = \Delta_c + \lambda R$ with $R = (\chi_c - \chi_v)/2$ and $0 \leq \lambda \leq 1$. This interpolation changes only the weight of the correction in Eq. (50). Write $q_\lambda = (d_\lambda^*, \phi_\lambda^*)^T$ for a branch of stationary points and $\mathcal{H}_\lambda$ for the Hessian there. Differentiating $\nabla D_\lambda(q_\lambda) = 0$ gives

$$\frac{\mathrm{d}q_\lambda}{\mathrm{d}\lambda} = -\mathcal{H}_\lambda^{-1} \nabla R(q_\lambda), \qquad \frac{\mathrm{d}D_\lambda(q_\lambda)}{\mathrm{d}\lambda} = R(q_\lambda). \tag{56}$$

The first relation in Eq. (56) requires a nonsingular Hessian. In the second, the terms from motion of the optimum vanish by stationarity. This permits a direct comparison of a local prediction for the displacement with a fresh minimization at full weight.

At the direct minimum $R = -0.004535$ and $\nabla R \simeq (-0.01200, -0.000354)^T$ in the coordinates $(d, \phi)$. Equation (56) gives initial slopes of 0.03060 and $-0.00558$ for the two coordinates. Extrapolating to unit weight overestimates the actual dimension shift of 0.02930 by 4.4%. The packing fraction decreases by 0.00542.

Figure 4 shows the solutions at 21 equally spaced weights. The curvature after minimization over density remains positive at every sampled weight. Integrating the first component of Eq. (56) by the trapezoidal rule gives 0.0292962, within $10^{-6}$ of the displacement obtained from the two separate minimizations. Both calculations use the same structural approximation.

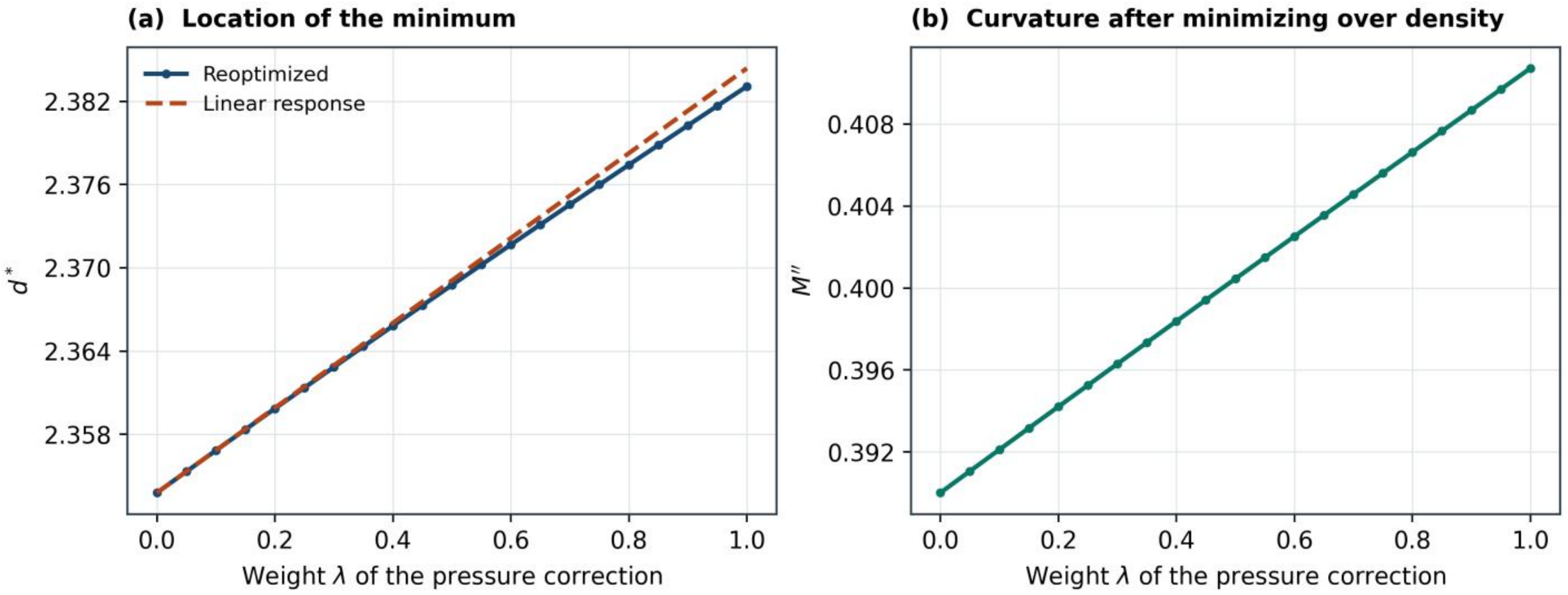

*Figure 4. (a) Dimension of the minimum as the pressure correction is included. The dashed line is the tangent at zero weight. (b) Curvature of the density-minimized RMPE at the same 21 weights.*

### 4.4. Separating the effects of pair structure and contact pressure

The two prescriptions above use one RDF. We now change the structure itself by solving the OZ equation with the PY [7] and HNC [16] closures, retaining the same continued radial measure. Write $h = g - 1$, denote the direct correlation by $c$, and let $\gamma = h - c$. For a radial function $u$, the Fourier transform divided by the volume of the unit ball is

$$\bar{u}(k) = d \int_0^\infty r^{d-1} \Omega_d(kr) u(r) \, \mathrm{d}r, \qquad \Omega_d(x) = \Gamma(d/2)(2/x)^{d/2-1} J_{d/2-1}(x). \tag{57}$$

In Eq. (57), $J_\nu$ is the Bessel function of the first kind and $\Omega_d(0) = 1$. The number density in units of the inverse unit-ball volume is $z = 2^d \phi$. Solving $\bar{h} = \bar{c} + z\bar{c}\bar{h}$ gives

$$\bar{\gamma}(k) = \frac{z\bar{c}(k)^2}{1 - z\bar{c}(k)}, \qquad \gamma(r) = \frac{d \int_0^\infty k^{d-1} \Omega_d(kr) \bar{\gamma}(k) \, \mathrm{d}k}{2^d \Gamma(1 + d/2)^2}. \tag{58}$$

Equation (58) removes the discontinuity of the hard core from the quantity transformed back to real space. Both closures impose $g = 0$ inside the core. Outside it the two predictions are

$$g_{\mathrm{PY}} = 1 + \gamma_{\mathrm{PY}}, \qquad g_{\mathrm{HNC}} = \exp(\gamma_{\mathrm{HNC}}), \qquad r > 1. \tag{59}$$

We solved Eq. (59) with $c = g - 1 - \gamma$ by damped Newton iteration. In PY the unknown $c$ vanishes outside the core. In HNC it extends over the full radial mesh. Each solution supplies the direct pair entropy from Eq. (17). For closure $X$ we minimized over density at each $d$, using either the common thermodynamic input of Eq. (7) or the contact value of that solution in Eq. (6),

$$M_X(d) = \min_\phi \left[ -B(d) \int_0^\phi g_X(1^+; d, t) \, \mathrm{d}t - s_{2,X}(d, \phi) \right]. \tag{60}$$

We performed two minimizations for each OZ solution. In Figure 5(a) we used Eq. (7) for all three structures. At a given packing fraction only the pair entropy then differs among them, although the imposed pressure can disagree with the contact value. In Figure 5(b) we used Eq. (60) for each structure. This enforces the virial contact relation but does not ensure agreement with the fluctuation compressibility. We integrated the pair entropy directly in both cases and verified that each minimum on the homogeneous branch lay inside its search interval.

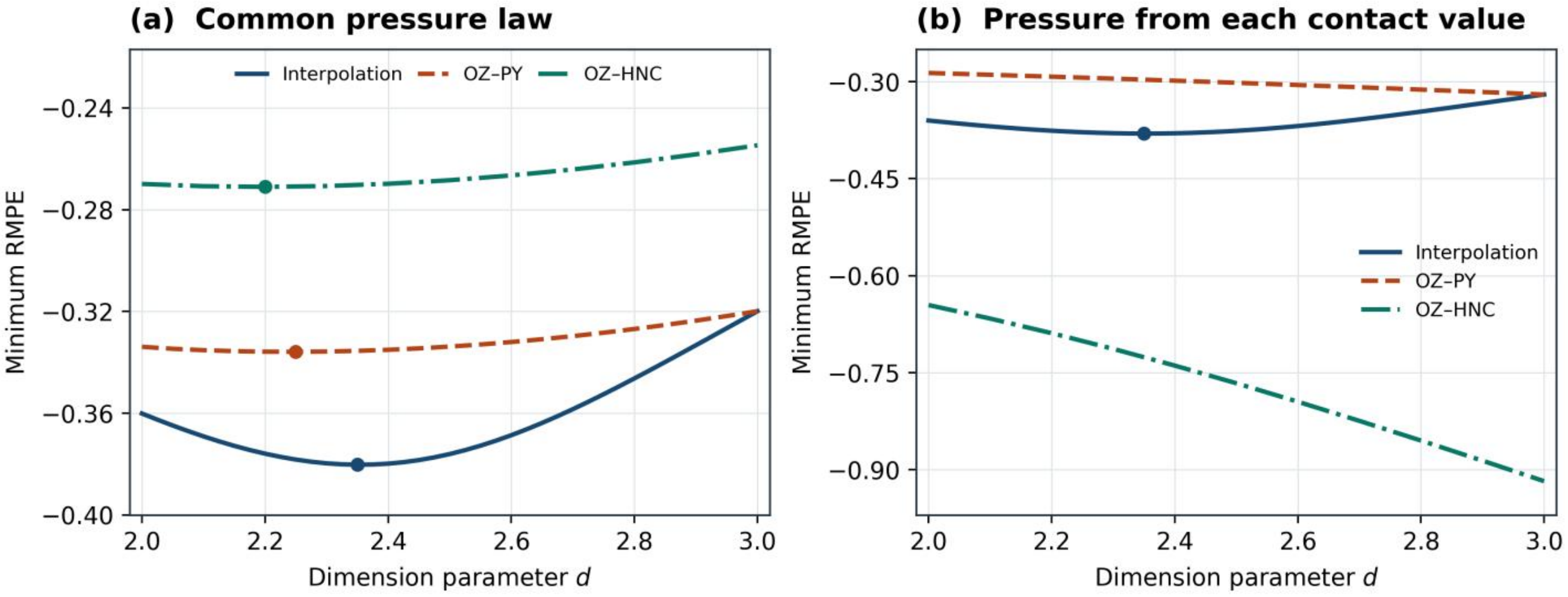

*Figure 5. Minimum RMPE over packing fraction at each dimension. (a) All three pair distributions are combined with the pressure law of the interpolation. (b) The pressure follows from each distribution at contact. The interpolation gives the same curve in both panels. Lines connect the initial samples and dots mark interior grid minima. The vertical scales differ.*

With the common pressure, we estimated the positions of the shallow minima by local interpolation. A parabola through the lowest sampled point and its two adjacent points gives 2.240 for OZ–PY and 2.195 for OZ–HNC. Refinement gives 2.239 and 2.177, respectively. A further HNC calculation with spacing 0.05 in dimension gives 2.181. Only the approximate location near 2.18 is resolved for HNC. At $d = 2.15$ and $2.20$ the refined depths differ by just $1.8 \times 10^{-5}$.

With contact pressures, both OZ curves decrease at every sampled step. From $d = 2$ to $3$, the refined PY minimum decreases from $-0.2866$ to $-0.3199$ and the HNC minimum from $-0.6475$ to $-0.9184$. The corresponding HNC minimum at $d = 3$ occurs at $\phi = 0.514$, above the reference freezing fraction. It describes a continuation of the homogeneous solution and need not be accessible in a stable suspension.

The change can be measured without fitting a parabola. Subtract the minimum at $d = 2$ from that at $d = 3$, optimizing the packing fraction separately at each dimension. On the refined PY grid the difference changes from $+0.0141$ with the common pressure law to $-0.0333$ with the contact pressure. For HNC it changes from $+0.0157$ to $-0.2709$. These differences compare the two ends of the interval. The intermediate samples establish the direction of the change at each step.

To identify the origin of the reversal, differentiate Eq. (60) along the minimizing branch. At an interior minimum the derivative with respect to packing fraction vanishes, leaving

$$M_X{}'(d) = -B(d) \int_0^{\phi_m} \left[(\ln 2) g_X + \partial_d g_X\right]_{r=1^+} \mathrm{d}t - \partial_d s_{2,X}(d, \phi_m). \tag{61}$$

In Eq. (61) the first term contains contact values along the entire compression path. The second samples the distribution of neighbors at the final packing fraction. The two slopes cancel at an intermediate dimension in the interpolation. For the two OZ closures the sampled results show how changing only the thermodynamic input for a given family of RDFs can remove an apparent reversal. A calculation on a finite grid cannot exclude a narrow stationary region between samples or rank the closures by accuracy.

For PY we used 21 dimensions, 36 core nodes, a wave-number cutoff of 200, and a radial cutoff of 12. We repeated the calculation at 11 dimensions with 54 nodes and cutoffs of 350 and 15. For HNC we used 11 dimensions, 15 nodes per diameter, and cutoffs of 100 and 7, then seven dimensions with 22 nodes and cutoffs of 160 and 9. The last HNC check used 27 nodes and cutoffs of 210 and 10. For the contact pressures, the maximum changes in depth at shared dimensions were 0.000015 for PY and 0.00212 for HNC on the first refinement. These are convergence diagnostics for the discretization. At the three-dimensional PY minimum the refined contact value and susceptibility agree with their analytic forms [8, 9] within 0.000005. The changes caused by switching closures are much larger.

## 4.5. Reconstructing the entropy at fixed dimension

Particle tracking gives the distribution of neighbor distances needed in Eq. (17). Thorneywork et al. [18] measured pair correlations in colloidal monolayers. Royall et al. [19] used three-dimensional confocal data to infer effective interactions. Such measurements can reveal whether an effective hard diameter adequately describes the near-contact region.

An estimate from osmotic pressure requires two observables at the same state points. Particle coordinates give $g_{\mathrm{obs}}(r; \phi)$, and the osmotic equation of state gives $Z_{\mathrm{obs}}(\phi)$. In this case Eq. (6) becomes

$$s_{\mathrm{ex,obs}}(\phi) = -\int_0^{\phi} \frac{Z_{\mathrm{obs}}(t) - 1}{t} \, dt. \tag{62}$$

The observed RMPE is then reconstructed as

$$\Delta_{\mathrm{obs}}(d, \phi) = s_{\mathrm{ex,obs}}(\phi) + C(d)\phi \int_0^{\infty} r^{d-1} \, \Psi[g_{\mathrm{obs}}(r)] \, dr. \tag{63}$$

The monodisperse hard-core calculation assumes a well-defined exclusion diameter. Residual electrostatic forces or softness can give a nonzero excess internal energy. For a mixture, partial RDFs enter the pair entropy with mole-fraction weights [18]. Replacing them by a single average RDF generally changes the result because $\Psi$ is nonlinear.

For positive RDF estimates $g_i$ outside the core, let $w_i = r_i^{d-1}\Delta r_i$ be the radial weights. At fixed packing fraction the first-order variance for independent bin errors is

$$\sigma_{s_2}^2 \simeq [C(d)\phi]^2 \sum_i \quad w_i^2 \, [\ln g_i]^2 \sigma_{g_i}^2. \tag{64}$$

Equation (64) treats the positive bins as independent. Integration over the known core avoids taking a logarithm at zero. Correlations between bins, and between the pressure and structural measurements, enter the propagation of uncertainty in Sec. 4.8.

A spatial average can conceal large variations from particle to particle. Comparing the distribution of local pair entropies [20] with bond-orientational order can distinguish a shift throughout the liquid from changes confined to small ordered domains. The total excess entropy still requires a separate thermodynamic measurement.

A pressure measurement at the target concentration alone does not determine the integral in Eq. (62). A measured excess free energy at that concentration can replace the integral for athermal particles.

A concentration series can bracket the minimum even if it ends before the first zero. Resolving a zero additionally requires opposite signs outside the experimental uncertainty.

### 4.6. Entropy zeros and colloidal phase boundaries

Thorneywork et al. [21] inferred the equation of state of a tilted colloidal monolayer from density profiles. Their Fig. 1(c) plots the compressibility factor $Z = \Pi/(\rho k_{\mathrm{B}} T)$, where $\rho$ is the number per unit area. At coexistence the liquid and hexatic phases have the same osmotic pressure but different densities, so their values of $Z$ differ. The density gap near area fraction 0.68 and the orientational correlations identify a first-order liquid–hexatic transition. Two interface analyses in their Fig. 3 give coexistence widths of 0.022 and 0.019, consistent with an interval of about 0.68–0.70. Hard-disk simulations also resolve this transition [22].

The calculated RMPE zero for disks is $\phi_0 = 0.6573$ in both prescriptions [14]. Using 0.68 as the experimental comparison point gives

$$\delta\phi_{2\mathrm{D}} \simeq 0.68 - 0.6573 \simeq 0.023, \qquad \delta\phi_{2\mathrm{D}}/0.68 \simeq 0.033. \tag{65}$$

The entropy zero lies about 3.3% below the experimental transition reference in Eq. (65). The difference is comparable to the coexistence width. The transition and an entropy zero are distinct observables. Their separation does not measure the error in a prediction of the RMPE.

In three dimensions, colloidal experiments show fluid–crystal coexistence as the concentration increases [23]. Bartlett, Ottewill, and Pusey [24] calibrated the concentration of each pure component of their binary system by assigning the onset of freezing the hard-sphere value $\phi_f = 0.494$. This value therefore provides a reference on the hard-sphere scale. It cannot also serve as an independent determination of the absolute volume fraction in those suspensions.

The reported three-dimensional RMPE zero is $\phi_0^{(v)} = 0.4552$, with $\phi_0^{(c)} = 0.4547$ [14]. Relative to the conventional freezing reference, the virial-route difference is

$$\delta\phi_{3\mathrm{D}} = 0.4940 - 0.4552 = 0.0388, \qquad \delta\phi_{3\mathrm{D}}/0.4940 \simeq 0.0785. \tag{66}$$

The two theoretical zeros differ by 0.0005, much less than the separation of either from freezing in Eq. (66). For a numerical check, we integrated Eq. (20) to 14 diameters and used the analytical PY result $\chi_c = (1 - \phi)^4/(1 + 2\phi)^2$ [8, 9] in Eq. (50). The zeros are 0.45469 and 0.45524, respectively, for the direct and virial calculations. Figure 6 distinguishes the experimental transition from the three-dimensional calibration.

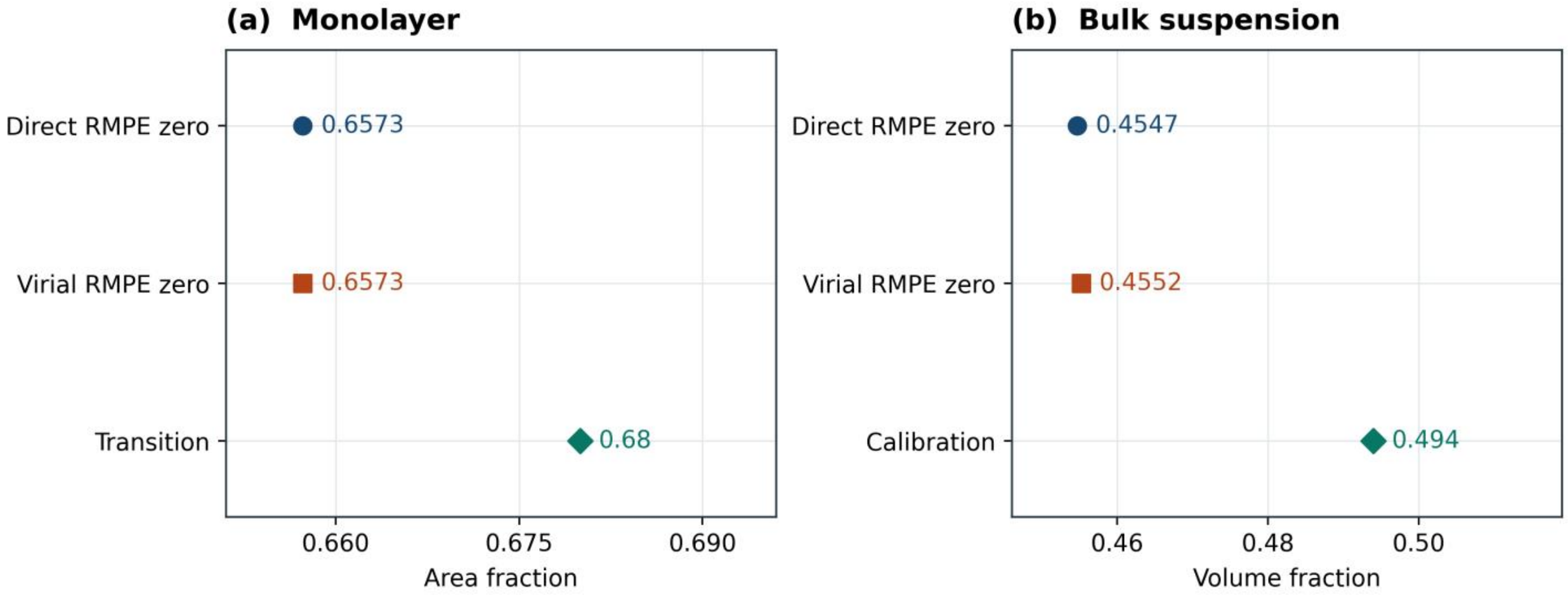

*Figure 6. Predicted RMPE zeros [14] compared with the monolayer transition [21] and the bulk freezing value used for calibration [24]. Only the transition marker in (a) is an experimental phase measurement.*

The offsets in Figure 6 would persist even if the phase boundaries were known exactly. Testing the RMPE itself requires both ingredients of Eq. (63) at matched states.

### 4.7. Contact fits, transport, and entropy scaling

A fit to the contact value assigns an effective dimension to a state of the fluid. To invert Eq. (2), define

$$\kappa_{\mathrm{obs}}(\phi) = \frac{1 - g_{c,\mathrm{obs}}(\phi)(1 - \phi)^2}{\phi}. \tag{67}$$

Equations (2) and (67) give $\kappa_{\text{obs}} = k_d$. Expanding Eq. (3) gives $k_d = ad^2 + bd + c$, where $a = 1/4 - k_2$, $b = -7/4 + 4k_2$, and $c = 5/2 - 3k_2$. Solving this quadratic for the fitted dimension gives

$$d_{\text{eff}} = \frac{-b \pm \sqrt{b^2 - 4a(c - \kappa_{\text{obs}})}}{2a}, \qquad 1 \leq d_{\text{eff}} \leq 3. \tag{68}$$

The monotonicity of $k_d$ proved in Sec. 3.2 ensures that the physical branch in $[1,3]$ is unique whenever $\kappa_{\text{obs}} \in [-1/2,1]$. If there is no admissible root, the contact closure fails at that state point. Figure 7 shows the model contact values at representative packing fractions. The inverse diagnostic is well-conditioned away from the dilute limit, because $\partial_d g_c = -\phi {k'}_d/(1 - \phi)^2 > 0$. In particular, for fixed $\phi$,

$$\frac{\partial d_{\text{eff}}}{\partial g_c} = -\frac{(1 - \phi)^2}{\phi {k'}_{d_{\text{eff}}}}, \tag{69}$$

so an uncertainty in contact measurement can be converted into an uncertainty in effective dimension. At $d = 2$ and $\phi = 0.50$, Eq. (69) gives approximately 0.667 per unit contact value. As $\phi \to 0$, the inverse contact problem becomes ill-conditioned, reflecting the fact that the contact values of different dimensions approach unity. This excludes dilute contact measurements as a precise dimension diagnostic even when the geometric dimension is well-defined.

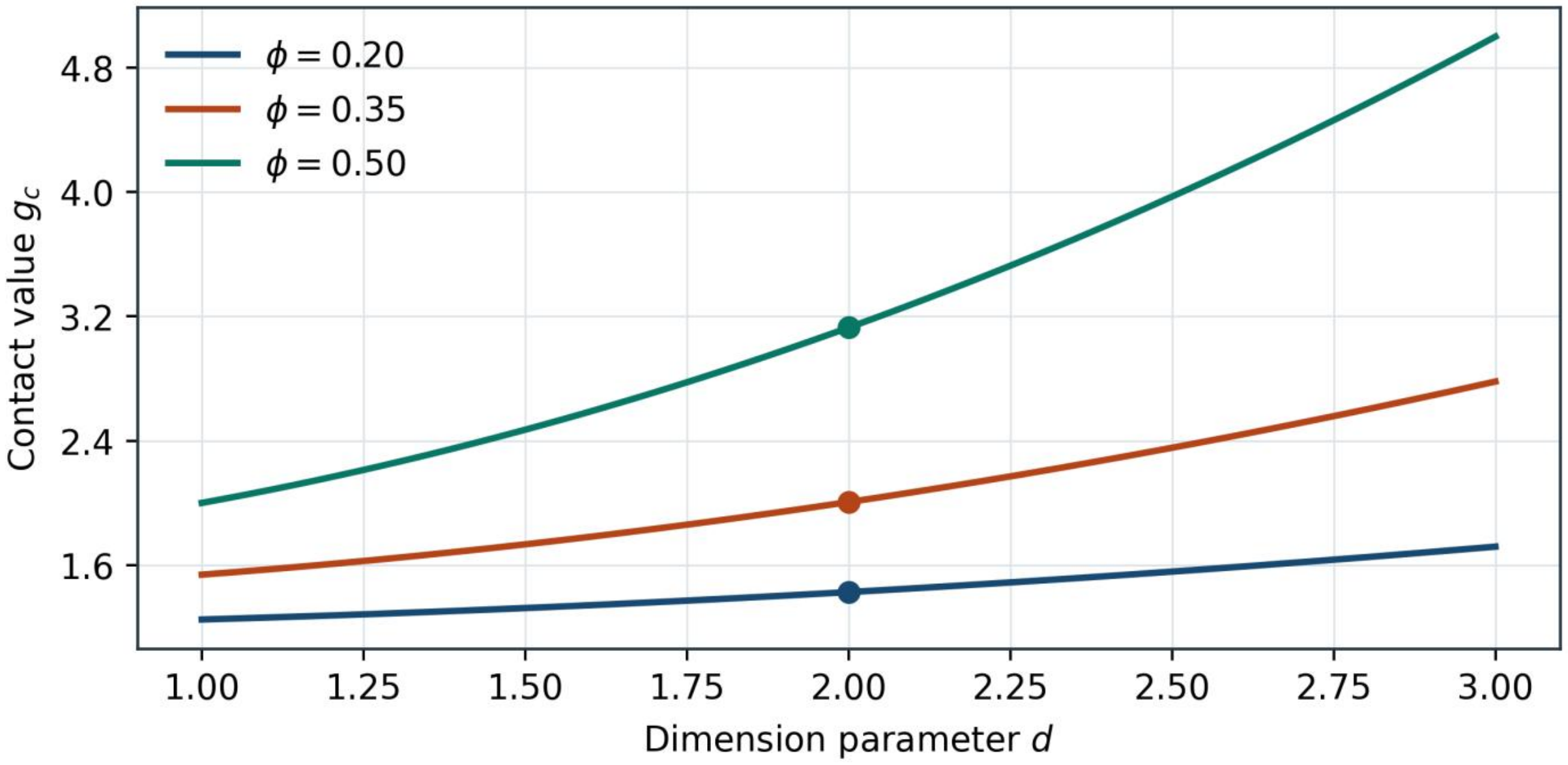

*Figure 7. Analytic contact-value continuation at three representative packing fractions. Each curve is strictly increasing with dimension, allowing inversion of measured contact values on the unique admissible branch. Points at $d = 2$ are model values.*

After fitting Eq. (68) at contact, one can test the inferred dimension by predicting the location and height of the second peak without further adjustment.

Repeating the fit at several concentrations in a rigid porous matrix tests whether the inferred dimension changes with crowding even though the pore geometry is fixed.

The entropy missed by a pair description also enters transport estimates. Under Rosenfeld scaling [25], $D^{\dagger} = A\exp(\lambda s_{\mathrm{ex}})$, replacing $s_{\mathrm{ex}}$ by $s_2$ changes the logarithm of the predicted reduced diffusivity by $-\lambda \Delta s$. For a fixed positive $\lambda$, the largest overestimate along a concentration series then occurs at the RMPE minimum. Testing this consequence with colloidal diffusion measurements [26] requires independent estimates of the slope and prefactor. Their constancy across dimensions cannot be assumed.

Santos, Saija, and Giaquinta [14] fitted the RMPE near its minimum and zero by the cubic

$$Y = X[2 + X + 0.9(1 + X)^2], \qquad X = \frac{\phi - \phi_0}{0.109}, \qquad Y = \frac{\Delta s}{|\Delta s_{\min}|}. \tag{70}$$

The cubic satisfies $Y(-1) = -1$, $Y'(-1) = 0$, and $Y(0) = 0$. Figure 8 shows the scaled curve. To test the scaling separately for each route, let $D$ denote the RMPE on that route and $M$ its minimum. Expansion about the zero gives

$$\frac{D(d,\phi)}{|M(d)|} = \frac{D_{\phi}(d,\phi_0)}{|M(d)|}(\phi - \phi_0) + \frac{D_{\phi\phi}(d,\phi_0)}{2|M(d)|}(\phi - \phi_0)^2 + \cdots. \tag{71}$$

The slope and curvature in Eq. (71) can be measured near the zero. Even a collapse of the rescaled curves would leave the location of $d^*$ undetermined, since division by the minimum magnitude removes precisely the depth being compared across dimensions.

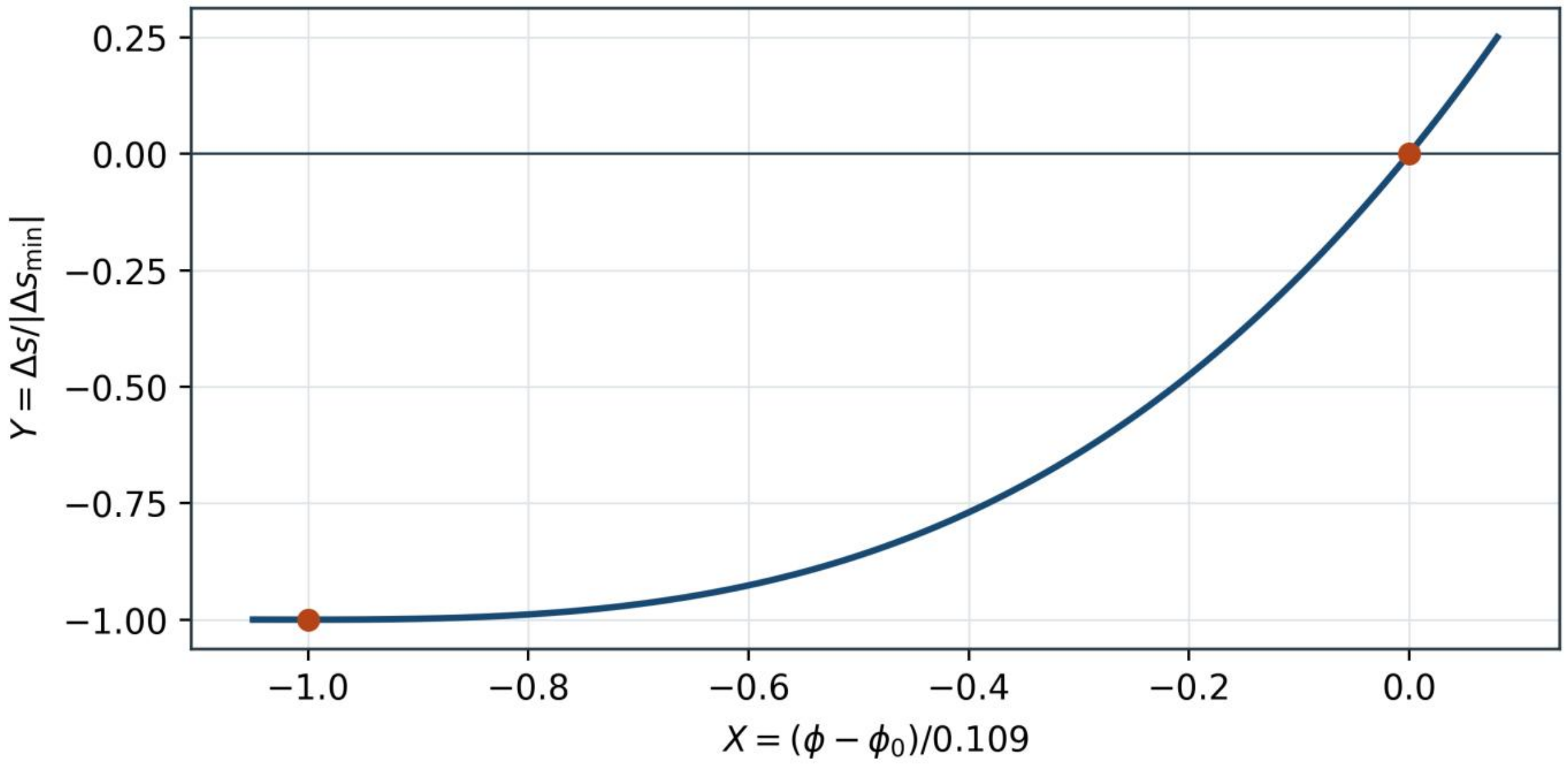

*Figure 8. Cubic approximation of Ref. [14], evaluated from Eq. (70). The two markers are constraints on the polynomial.*

### 4.8. Thermodynamic and structural uncertainties in microscopy

Dullens, Aarts, and Kegel [27] obtained a three-dimensional RDF and a free-energy density for colloidal spheres. Their Fig. 2D gives five displaced RDFs at nominal fractions of 0.05, 0.11, 0.19, 0.30, and 0.43. Their Fig. 4C combines pressure and chemical potential. Distinct experimental effects broaden the contact peak, including particle size dispersion and localization errors [28]. Near a wall, averaging over particle heights can further broaden the peak [29].

Royall et al. [30] discuss the diameter calibration required for such comparisons and review the monolayer coexistence interval used in Sec. 4.6. In scattering experiments, optical contrast can also change the measured structure factor at fixed underlying correlations [31].

For the bulk measurements of Ref. [27], let $f = F/V$ and let $f_{\mathrm{id}}$ be the ideal-gas free-energy density at the same temperature and density, with the same reference convention. For hard spheres the thermodynamic input is

$$s_{\mathrm{ex}} = -\frac{f - f_{\mathrm{id}}}{\rho k_B T} = Z - 1 - \frac{\mu - \mu_{\mathrm{id}}}{k_B T}. \tag{72}$$

The second equality follows from $f = \rho\mu - \Pi$. In three dimensions, integrating the core separately gives an estimate through the last reliable separation $R$,

$$\Delta_R = s_{\mathrm{ex}} + 4\phi + 12\phi \int_1^R r^2 \Psi[g_{\mathrm{obs}}(r)]\, \mathrm{d}r. \tag{73}$$

In Eq. (73), the hard core contributes $4\phi$. Tracking errors can transfer counts across the assumed boundary. This makes the first resolved bin particularly sensitive to both the diameter calibration and the radial averaging rule.

Let $\Sigma_g$ denote the covariance matrix of the positive RDF bins and $\Sigma_Z$ that of the measured compressibility factors. Absorbing the logarithmic derivative into the radial weights of Eq. (64) gives

$$\sigma_{s_2}^2 \simeq C(d)^2 \phi^2 \sum_{ij} w_i w_j \Sigma_{g,ij}, \qquad w_i = \Delta r_i r_i^{d-1} \ln g_i, \tag{74}$$

For the reconstruction in Eq. (62), add $a^{\mathsf{T}} \Sigma_Z a$ to Eq. (74), where $a_i$ is the quadrature weight divided by the corresponding packing fraction. For Eq. (72), propagate the measured free-energy variance instead. In either case, the variance of the difference includes $-2\,\mathrm{Cov}(s_{\mathrm{ex}}, s_2)$. Neither covariance accounts for the unobserved tail in Eq. (25).

## 4.9. Radial resolution and the sign of the residual entropy

A sign change involves the difference between two large contributions. To determine which experimental errors can reverse that difference, consider a monodisperse three-dimensional fluid at a fixed volume fraction. Write $y = Fv/(Vk_{\mathrm{B}}T)$, where $v$ is the particle volume. For an ideal free-energy density $y_{\mathrm{id}} = \phi(\ln\phi - 1)$ and pair entropy $s_{2,R}$ truncated at $R$, Eq. (72) gives

$$\Delta_R = \frac{y_0(R)-y}{\phi}, \qquad y_0(R) = \phi\left[\ln\phi - 1 - s_{2,R}\right]. \tag{75}$$

Equation (75) fixes the threshold free-energy density for a change of sign. Adding the same term $a\phi$ to both free energies leaves $\Delta_R$ invariant. Changing the reference on only one side introduces a constant offset. An error $\delta y$ at fixed $\phi$ changes the inferred entropy by $-\delta y/\phi$.

Suppose that the uncertainties in the dimensionless free-energy density and the resolved pair entropy are bounded in magnitude by $e_y$ and $e_2$. Let $E_R$ bound the contribution beyond $R$ as in Eq. (25). The integrand $\Psi$ is nonnegative, so adding the omitted shells can only raise the direct RMPE. For the observed estimate $\widehat{\Delta}_R$ this gives the interval

$$\widehat{\Delta}_R - e \leq \Delta_c \leq \widehat{\Delta}_R + e + E_R, \qquad e = e_y/\phi + e_2. \tag{76}$$

Equation (76) requires no assumption of independent errors. The lower bound must be positive to establish a positive sign, or the upper bound negative to establish a negative sign. The bound $e_2$ must include any bias due to radial binning. A variance alone does not give a deterministic bound.

To isolate the effect of radial resolution, we use the three-dimensional PY solution as a controlled example. For $1 \leq r \leq 3$ we replace the RDF by its value at each of 20 midpoints $r_i = 1.05 + 0.10i$. Integration over the spherical shell gives

$$s_{2,\mathrm{bin}} = -4\phi - 12\phi \sum_{i=0}^{19} w_i\, \Psi[g(r_i)], \qquad w_i = \frac{(r_i+0.05)^3-(r_i-0.05)^3}{3}. \tag{77}$$

In Figure 9(a) the continuous integral through 12 diameters gives a zero at 0.45469. Truncation at three diameters moves it to 0.46354. Midpoint sampling in Eq. (77) moves it further to 0.47035. At $\phi = 0.46$ the three estimates are $+0.0464$, $-0.0270$, and $-0.0762$. The observation radius alone can therefore reverse the sign even with an exact thermodynamic input for the chosen model. For actual shell averages, convexity implies $\Psi(\langle g \rangle) \leq \langle \Psi(g) \rangle$ with the same radial weights. That inequality need not hold for midpoint sampling.

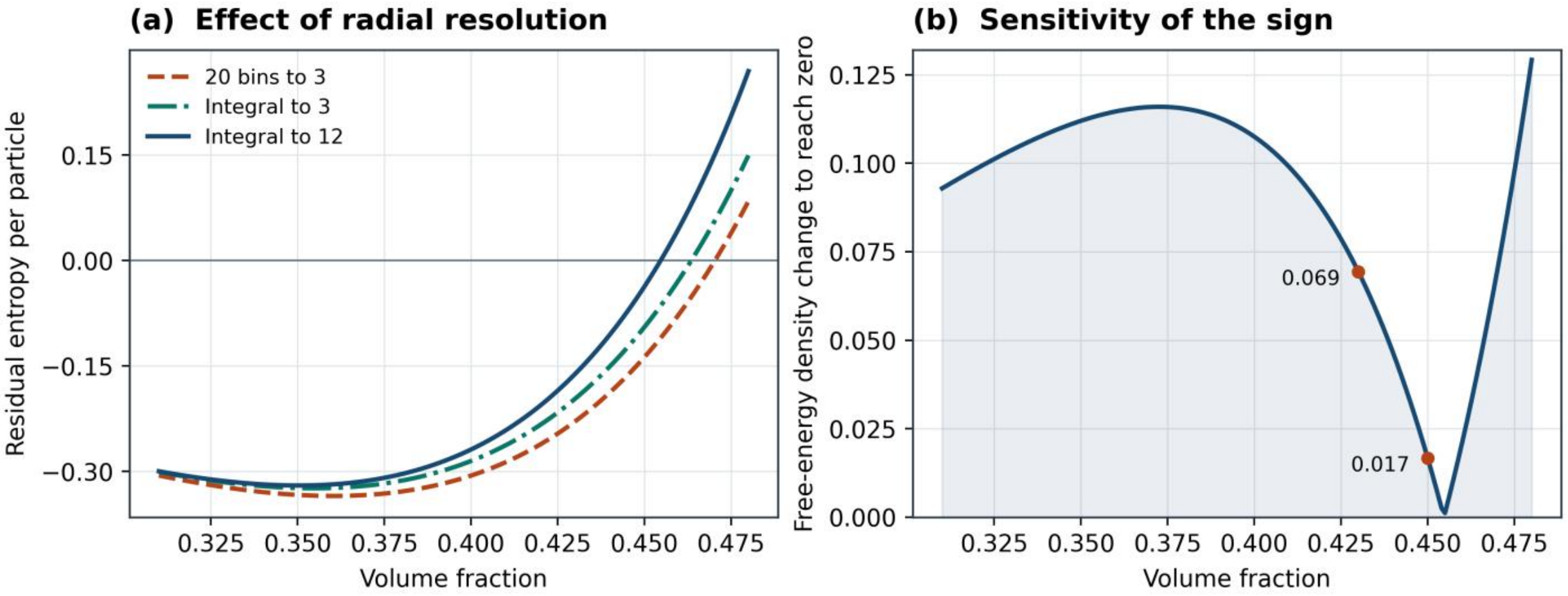

*Figure 9. Resolution effects for a calculated three-dimensional PY fluid. (a) Direct RMPE with continuous integration to 12 or 3 diameters and with midpoint sampling to 3 diameters. (b) Absolute change in dimensionless free-energy density needed to bring the 12-diameter result to zero with the RDF held fixed. Both panels use the same pressure law.*

Figure 9(b) gives the change in $y$ required to reach zero with fixed structure, $\phi|\Delta_{12}|$. It falls from 0.0694 at $\phi = 0.43$ to 0.0167 at $\phi = 0.45$. The allowed error in the free energy thus becomes much smaller as the theoretical crossing is approached.

One can test the thermodynamic input without an RDF. A stable homogeneous fluid with positive susceptibility has $y''(\phi) = 1/(\phi\chi) > 0$. For three concentrations $a < b < c$, put $t = (b - a)/(c - a)$. If each measured ordinate differs from a convex curve by at most $e_y$ at fixed abscissa, then

$$\hat{y}_b - (1 - t)\hat{y}_a - t\hat{y}_c \leq 2e_y. \tag{78}$$

To obtain Eq. (78), insert the convexity inequality for the true free energy and maximize the contribution of the three errors. A positive excess above the chord thus imposes a lower bound on the largest ordinate error. The test is unchanged by an additive term proportional to concentration. It constrains the three measurements jointly and cannot identify the source of an individual discrepancy.

### 4.10. Reconstruction from the colloidal measurements of Dullens et al.

Figure 10 compares the two measured quantities before subtraction. We read the open circles in Fig. 2D and the filled circles in Fig. 4C of Ref. [27], excluding simulation crosses and theoretical curves. For each of the five RDF labels we selected the nearest of the nine free-energy abscissas and used that fraction in both terms of Eq. (75). The largest difference was 0.00591. For the RDF labeled 0.05, the two readings of the nearest fraction were 0.0441 and 0.0452. Only the latter rounds to 0.05. The plots alone cannot establish exact correspondence between states.

In the 513 by 449 pixel image the RDF markers are about four pixels apart. The five displaced plateaus imply offsets of 8, 6, 4, 2, and 0 from top to bottom. We located the upper and lower arcs near visually selected centers, subtracting these offsets after conversion to RDF units. The second analysis recalibrated both axes and fitted the entire rim, excluding the darkest pixels to reduce interference from the theoretical curves. It used the same initial positions. The two readings test sensitivity to extraction from one image and are statistically dependent.

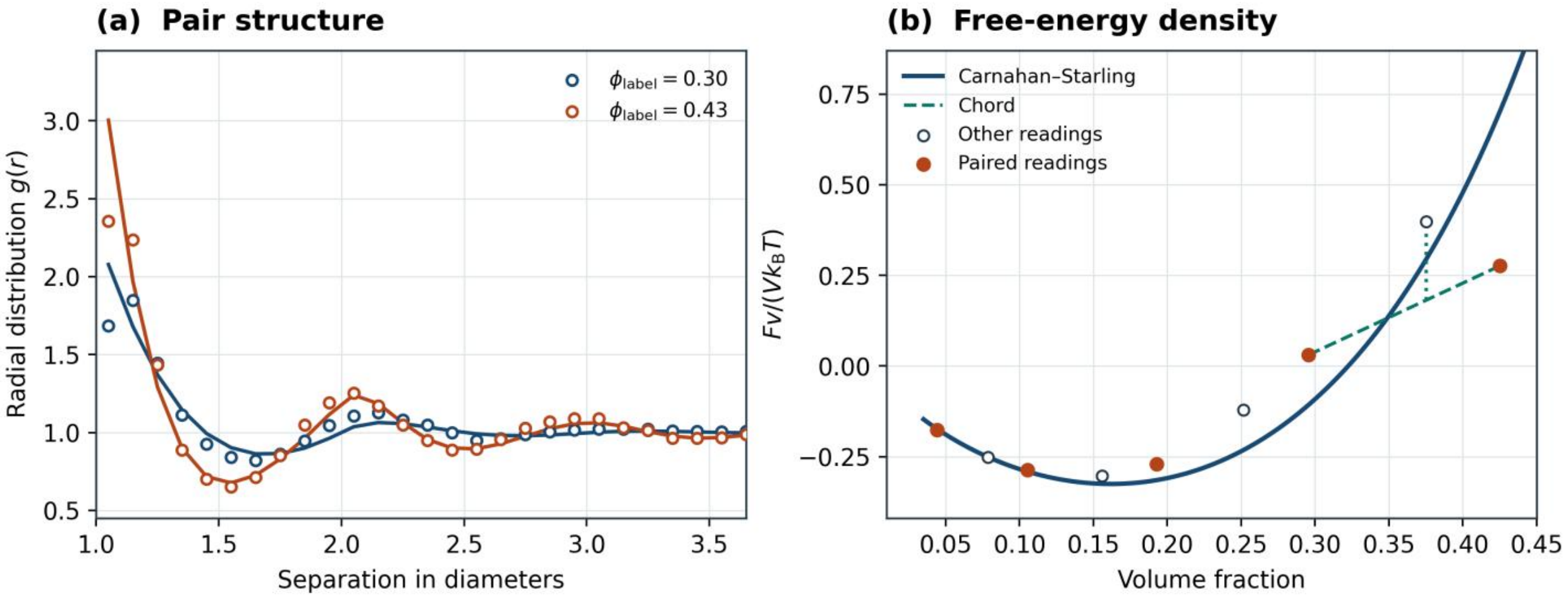

*Figure 10. (a) Pair distributions read from the two densest traces of Ref. [27] and PY predictions at the paired fractions. (b) Nine free-energy readings, with the five paired states filled. The solid curve is the Carnahan–Starling prediction [10]. The dotted segment shows the departure of the penultimate point from the chord through its neighbors.*

For the first reading of the 881 by 232 pixel thermodynamic image, we used intensity-weighted marker centers. Table I gives the free-energy density and both entropy terms. We treated the particles as monodisperse, set the RDF to zero inside one diameter and used Eq. (77) for the exterior. We evaluated the PY solution at the same 20 radial midpoints and the paired volume fraction. Thus the comparison concerns $\Delta_3$ at a cutoff of three diameters, with $d = 3$ throughout.

*Table I. First reading. The first two columns give the RDF label and the paired volume fraction. The remaining columns give dimensionless free-energy density, excess entropy, pair entropy, their difference, the matched PY estimate, and the reconstructed estimate minus PY. The extra digits allow recalculation.*

| Label | Read φ | y | Excess | Pair | RMPE | PY bins | Diff. |
| --- | --- | --- | --- | --- | --- | --- | --- |
| 0.05 | 0.0441 | −0.1768 | −0.1114 | −0.1984 | 0.0870 | −0.0092 | 0.0963 |
| 0.11 | 0.1055 | −0.2869 | −0.5294 | −0.4538 | −0.0756 | −0.0496 | −0.0260 |
| 0.19 | 0.1928 | −0.2704 | −1.2434 | −0.8441 | −0.3993 | −0.1496 | −0.2497 |
| 0.30 | 0.2955 | 0.0302 | −2.3212 | −1.5235 | −0.7976 | −0.2898 | −0.5079 |
| 0.43 | 0.4253 | 0.2762 | −2.5045 | −2.9587 | 0.4541 | −0.2452 | 0.6993 |

For the second reading we fitted the tick positions and used the median center of the segmented marker at three intensity thresholds. Table II includes an additional estimate $y_{AB} = \phi\mu/(k_{\mathrm{B}}T) - \Pi v/(k_{\mathrm{B}}T)$ from Figs. 4A and 4B. At the highest concentration the pressure and chemical potential in reduced units are 3.0624 and 7.8388, giving $y_{AB} = 0.2750$ against $y = 0.2754$ from Fig. 4C. The three panels derive from the same measurements. This check detects transcription or unit errors but cannot establish measurement accuracy.

*Table II. Second reading of the same plots. Columns C and AB give the free-energy density from Fig. 4C and the combination of Figs. 4A and 4B, respectively. Only column C enters the RMPE estimate. PY uses the updated abscissa in each row.*

| Label | Read φ | C | AB | Excess | Pair | RMPE | PY bins |
| --- | --- | --- | --- | --- | --- | --- | --- |
| 0.05 | 0.0452 | −0.1765 | −0.1714 | −0.1900 | −0.2132 | 0.0233 | −0.0097 |
| 0.11 | 0.1059 | −0.2844 | −0.2871 | −0.5601 | −0.4571 | −0.1030 | −0.0500 |
| 0.19 | 0.1933 | −0.2685 | −0.2683 | −1.2547 | −0.8433 | −0.4114 | −0.1503 |
| 0.30 | 0.2960 | 0.0307 | 0.0329 | −2.3212 | −1.5406 | −0.7806 | −0.2904 |
| 0.43 | 0.4258 | 0.2754 | 0.2750 | −2.5008 | −2.9506 | 0.4497 | −0.2436 |

Figure 11 shows the discrepancy at every paired state. The root-mean-square difference from the matched PY estimate is 0.405 on the first reading and 0.398 on the second. These values describe the five points without weighting by measurement errors. In the first analysis, at $\phi = 0.2955$ the excess entropy contributes $-0.505$ and the negative pair entropy $-0.003$ to the difference. At $\phi = 0.4253$ their contributions are $+0.827$ and $-0.128$. The reversal of the thermodynamic discrepancy between the last two states excludes a single additive reference shift as its sole explanation.

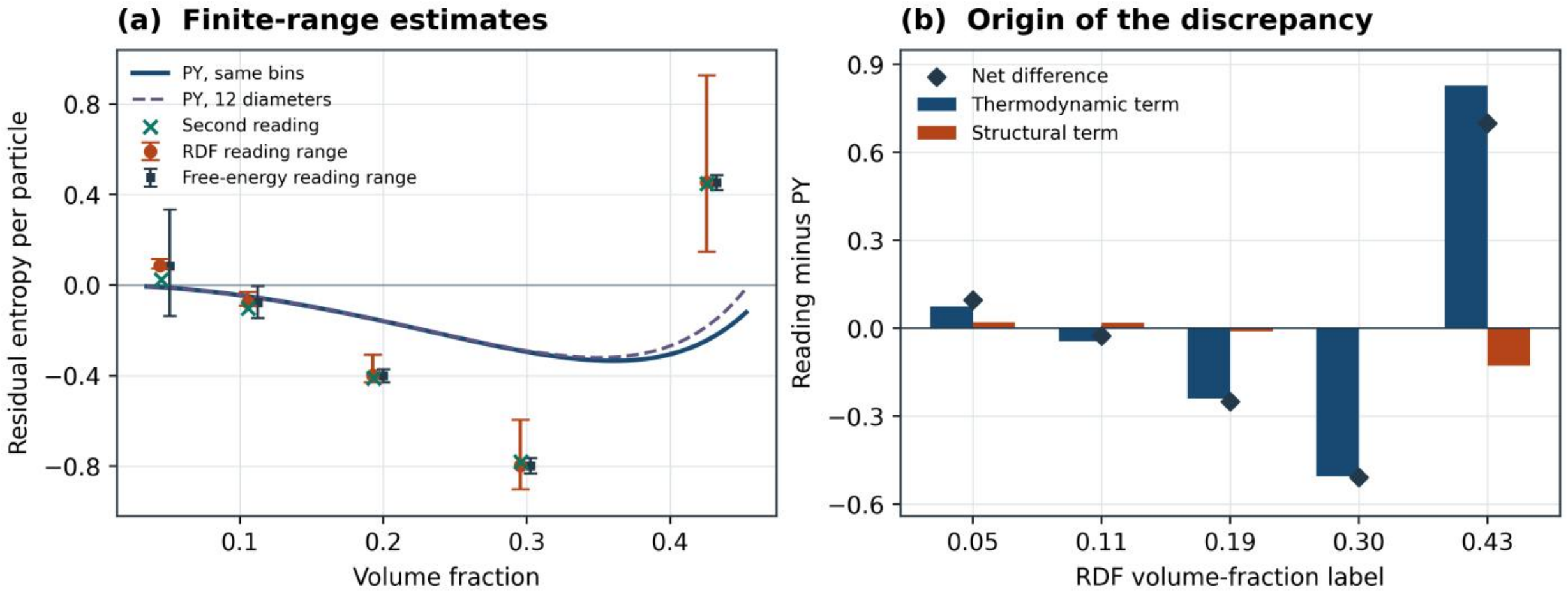

*Figure 11. (a) Estimates through three diameters and PY predictions. Orange circles and horizontally offset squares represent the same first reading with separate RDF and free-energy sensitivity ranges. Crosses give the second reading. (b) Differences in excess entropy and negative pair entropy on the first reading. Diamonds show their sum.*

For the first reading we varied each RDF ordinate by at most one pixel, or $1/16.19$ in $g$, taking the extrema of $\Psi$ over each interval. We separately varied both free-energy coordinates by one pixel in either direction. At the largest fraction these tests give ranges of 0.148 to 0.927 and 0.421 to 0.487. At the lowest fraction the free-energy range alone spans $-0.136$ to $+0.334$. These ranges describe image sensitivity and exclude experimental scatter. They cannot be used as confidence intervals.

The reference in Eq. (75) can be checked against the CS line in Fig. 4C of Ref. [27]. Fitting an additional term $a\phi$ to the plotted line at 57 image columns away from markers gives $a \simeq 0.005$. By contrast, at the highest fraction the first reading gives $y = 0.2762$, compared with $y_0(3) = 0.4694$. Replacing only the free-energy input by the PY value 0.6281 or the CS value 0.7027 gives residuals of $-0.373$ or $-0.549$. These substitutions isolate the thermodynamic contribution and do not constitute further measurements.

Structure also matters. At the same concentration, replacing just the first observed bin with its PY value raises the estimate from 0.454 to 0.812. The estimates before substitution through two, three, and four diameters are 0.278, 0.454, and 0.498. Position errors, approximately 4% size dispersion, and noise in nearly flat RDF tails all affect the nonlinear pair integral [27, 28]. Convexity of $\Psi$ produces a positive bias when a noisy RDF is used without correction.

For the last three free-energy points the middle ordinate exceeds the chord by 0.2170 on the first reading and 0.2168 on the second. Equation (78) requires at least one ordinate error of approximately 0.1085 or larger at fixed abscissas on the first reading. The corresponding excess from the pressure and chemical potential on the second reading is 0.2184. Dullens et al. [27] describe how the small insertion volume at high density amplifies the errors in these measurements. The convexity test cannot determine which point or which observable accounts for the deviation.

We also interpolated the free-energy density $y$ linearly between adjacent points in Fig. 4C at each RDF label $q$ within the measured range. Keeping the measured RDF fixed changes the pair term from $s_2$ at the paired fraction $\phi$ to $(q/\phi)s_2$. At $q = 0.05$ the two estimates change from $+0.0870$ and $+0.0233$ to $+0.0238$ and $-0.0182$. The factor $1/q$ multiplying the free-energy density amplifies small differences between readings. At 0.11, 0.19, and 0.30 both estimates remain negative. The label 0.43 lies above both largest abscissas, 0.4253 and 0.4258. We did not extrapolate. The interpolated values measure sensitivity to pairing and supply no additional observations.

At $\phi = 0.4253$, the direct OZ–PY calculation of Sec. 4.4 gives $-0.2452026$ on the same bins, within $2 \times 10^{-6}$ of the Laplace inversion. This agreement checks the implementation of PY. The much larger discrepancy between theory and the two reconstructions remains unresolved because the available data do not constrain the uncertainty in the free energy sufficiently to assign a sign.

## 4.11. Extension from bulk fluids to planar confinement

The bulk theory assumes translational invariance. Near a planar wall the one-body density becomes $\rho(z)$ and the pair correlation depends on the two normal coordinates, $g_{\parallel}(R; z_1, z_2)$, in addition to the lateral separation $R$. The natural surface-resolved pair entropy per particle is

$$s_{2,\parallel}^{\mathrm{loc}}(z) = -\frac{1}{2}\int dz'\, \rho(z') \int d^{d-1}R\, \Psi\left[g_{\parallel}(R; z, z')\right]. \tag{79}$$

Integrating $\rho(z)s_{2,\parallel}^{\mathrm{loc}}(z)$ over height gives the pair contribution per unit wall area. A local residual entropy $\Delta s_{\parallel}(z) = s_{\mathrm{ex}}^{\mathrm{loc}}(z) - s_{2,\parallel}^{\mathrm{loc}}(z)$ also requires a convention for assigning the excess free energy to layers relative to an ideal gas with the same profile. For accessible width $H$, subtraction of a bulk reference at the same temperature and chemical potential gives the surface excess for both walls per unit projected area,

$$\Gamma_{\Delta s}(H) = \int_0^H \left[\rho(z)\Delta s_{\parallel}(z) - \rho_b \Delta s_b\right]\, \mathrm{d}z. \tag{80}$$

Equation (79) requires correlations both within and between layers. Confocal microscopy resolves the density profile and intralayer correlations in a rough slit [29]. For a geometric reference, consider the shell of radius $r$ around a particle at height $z$ in a three-dimensional slit of accessible width $H$. The cosine of its polar angle is uniform on $[-1,1]$.

The walls restrict this cosine to $[-z/r, (H - z)/r]$ within that interval. The accessible fraction of shell area is therefore $[\min(z, r) + \min(H - z, r)]/(2r)$, as shown in Figure 12.

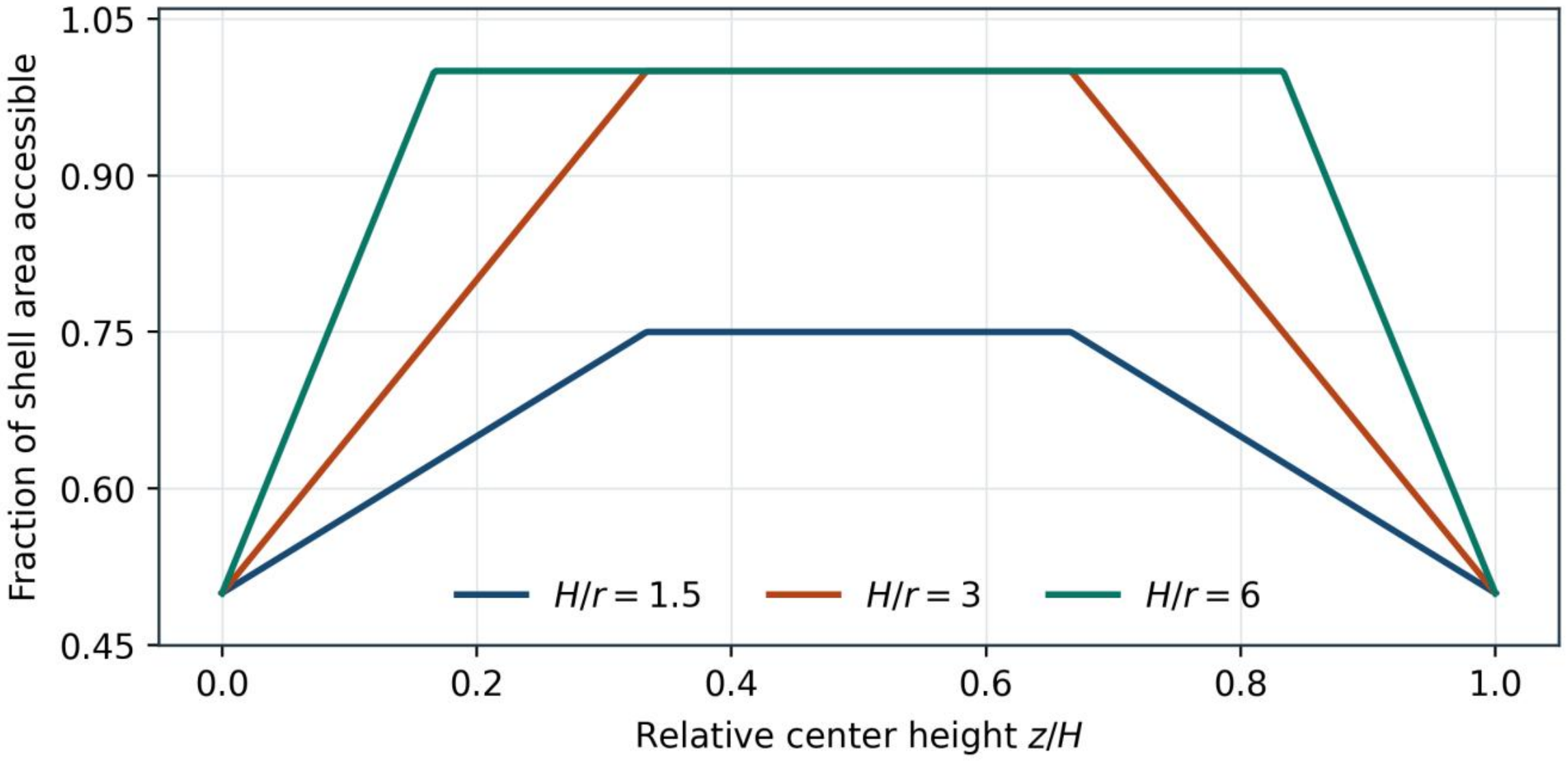

*Figure 12. Fraction of a spherical shell within the region accessible to particle centers. The curves give the geometric weight before any density layering or pair correlations are included.*

The center of a wide slit approaches bulk behavior when density oscillations generated by the two walls have decayed. A single effective dimension cannot describe the height dependence in Eq. (79) when the oscillations overlap. A separate Monte Carlo calculation for finite hard-disk systems compared configurational entropies under different boundary conditions [32].

A useful control is the difference between the pair entropy near either wall and that at the center of the slit. Comparing the two walls separately can reveal asymmetry of their surface potentials.

For identical walls the large-width limit of Eq. (80), divided by two, gives the excess per wall if the two interfacial regions cease to overlap. A width series can test this limit.

## 4.12. Geometric interpretation of the continuation dimension

The radial measure $r^{d-1}\,\mathrm{d}r$ in Eq. (17) sets the geometric weight of neighbors at separation $r$. For example, in a uniform three-dimensional fluid the area of a spherical shell grows as $r^2$. A wall removes part of the shell even in the absence of correlations, as illustrated in Figure 12. To isolate this geometric effect, choose a reference point uniformly in the region accessible to particle centers. Let $V_{\mathrm{acc}}(r)$ be the mean accessible volume within distance $r$ of that point. Suppose that over a specified range of separations it obeys the power law

$$V_{\mathrm{acc}}(r) = A r^{d_{\mathrm{g}}}, \tag{81}$$

where $A$ is a positive constant and $d_{\mathrm{g}}$ is the geometric exponent. Differentiation gives the volume of the accessible shell,

$$\mathrm{d}V_{\mathrm{acc}}(r) = A d_{\mathrm{g}}\, r^{d_{\mathrm{g}}-1}\,\mathrm{d}r. \tag{82}$$

For the volume law in Eq. (81), the shell weight in Eq. (82) agrees with the model up to a constant factor when $d_{\mathrm{g}} = d$. Equal exponents need not imply equal shell occupancies. Interparticle correlations also affect occupancy, so the contact fit in Sec. 4.7 cannot by itself determine the geometric exponent.

The shell decomposition in Sec. 4.2 sets the length scales for this test. The share of the dimension derivative supplied by neighbors beyond two diameters is nearly twice their share of the structural integral. A measurement confined to the first shell would miss this sensitivity. A power law observed only at macroscopic distances would leave the geometry of the neighboring shells undetermined.

For a monolayer, one measures lateral distances and uses the number of particles per unit area. The hard-disk approximation requires vertical fluctuations small enough that the projected contact peak is not detectably broadened. If several heights are occupied, the appropriate structural measurement is $g_{\parallel}(R; z_1, z_2)$. Selecting a thin slice from a three-dimensional image does not confine the particles to that slice.

A narrow channel can prevent particles from passing one another. The hard-rod limit additionally requires transverse displacements small enough to give a well-defined longitudinal exclusion length. The relevant variables are line density, occupied length fraction, and longitudinal force. The RMPE zero in this system marks a change in correlations without a conventional freezing transition [6].

For a porous solid, segment the voids in a three-dimensional image and exclude points within one particle radius of the solid. Average the accessible volume over reference points using the same distance convention as for the RDF. By Eq. (81), doubling the radius multiplies the volume by $2^{d_{\mathrm{g}}}$. The direct and pressure-derived dimensions, 2.3538 and 2.3831, would give factors of 5.112 and 5.217, respectively. A single measured ratio near 5.2 could not establish either exponent. The ratio must be checked over the separations sampled by the entropy integral.

The choice of distance matters. Counting sites reached along connected paths measures growth with path length [12]. Counting accessible voxels inside a Euclidean ball measures growth with straight-line distance. Only a consistent choice permits comparison with the dimension inferred from Eq. (68). The pressure law and the distribution of neighbors beyond contact can then be tested separately.

### 4.13. Distinguishing geometric effects from closure errors

A simulation can test thermodynamic consistency before searching for a minimum. At fixed density, compare the susceptibility obtained by differentiating the measured pressure with that inferred from long-wavelength fluctuations. Repeat at increasing system size to separate a finite-volume bias from a discrepancy that persists in the bulk limit.

The shell decomposition suggests a second test. Evaluate the increments in Eq. (73) over successive ranges of separation, applying the experimental bin widths and cutoff to the model RDF. The first interval tests the dominant contribution to the pair entropy. The outer intervals test the smaller terms needed to locate the minimum.

For a monolayer [18] and a bulk suspension [27], the appropriate thermodynamic integrations use area and volume fractions, respectively. In a slit, correlations measured only within each layer [29] omit the cross-layer pairs in Eq. (79).

Because the measured diameter fixes both contact and packing fraction [28, 30], each resampled configuration should be analyzed with the same diameter in the structural and thermodynamic calculations. Varying only the RDF would discard the resulting covariance.

To test for a preferred dimension, compare samples whose independently measured geometric exponents span both sides of the proposed minimum. For each sample, use a concentration series to locate the minimum over packing fraction. The intermediate sample must have a lower minimum than the samples on either side, with both differences resolved after propagating the measurement uncertainties. A concentration series in a single three-dimensional suspension cannot establish this ordering.

## 5. Conclusion

At an interior minimum, the entropy obtained from compression work and the entropy of the final pair distribution change at the same rate with dimension. In the interpolation between hard rods and hard spheres, the leading dilute term varies monotonically with dimension. At finite density the first shell alone falls short of balancing the change in compression work. More distant neighbors make up the difference.

The shallow minimum explains why the dimension near 2.383 reported in Ref. [14] is sensitive to the compressibility. Within either prescription, moving between the two candidate dimensions changes the optimized entropy by less than $0.00018\,k_{\mathrm{B}}$ per particle when the packing fraction is allowed to readjust. Agreement on the entropy to this precision can therefore conceal a difference in the location of the minimum.

The PY and HNC calculations reveal a stronger sensitivity. A minimum persists as a function of packing fraction at each dimension, but a minimum across the sampled dimensions appears only when both closures use the pressure law of the interpolation.

In the densest bulk sample of Ref. [27], matching the radial resolution leaves the reconstruction and the PY prediction with opposite signs. More precise free energies at the measured structural state points could resolve this discrepancy. A geometric interpretation of $d^*$ requires an additional measurement across samples. The growth of accessible volume over neighboring shells fixes their geometric weight independently of the correlations that determine their occupancy (Sec. 4.12).

Even if an exact continuation has no interior minimum, its appearance in an approximate theory is informative. Following the two slopes separately reveals how the pressure assigned to a given pair structure can change the ordering of entropy losses across dimensions.

## Author Contributions

Shiqi Zhou conceived the study, formulated the research questions, directed the theoretical and computational work, and oversaw the analysis, interpretation, and preparation of the manuscript.

## Data Availability Statement

The accompanying computational archive contains the numerical data underlying Figs. 1–12 and Tables I and II, both transcriptions of the plots in Ref. [27], and the results of the concentration-pairing and convergence tests.

## Code Availability Statement

The archive includes Python source code for the structural and thermodynamic calculations, a script for reproducing the figures and tables, regression tests, and the software environment used for the calculations.

## Conflicts of Interest

The author declares no competing interests.

## AI Use Disclosure

ChatGPT (OpenAI, 6.3 Astra) was used to assist with the digitization of published figures, data visualization, manuscript language editing, and cover letter preparation.

## Author Verification Statement

The author takes full responsibility for the scientific content, including the theoretical derivations, computational methods, analysis, interpretation, and conclusions. The accompanying computational archive documents comparisons with analytical limits, numerical convergence tests, and checks of the stationary solutions.